\documentclass[11pt]{article}
\usepackage{geometry}
\usepackage[utf8]{inputenc} 
\usepackage{url}            
\usepackage{booktabs}       
\usepackage{multirow}       
\usepackage{enumitem}
\usepackage{amsfonts}       
\usepackage{amsmath}        
\usepackage{nicefrac}       
\usepackage{microtype}      
\usepackage{multirow}
\usepackage{multicol}
\usepackage{graphicx}
\usepackage{times}
\usepackage{multirow}
\usepackage{subcaption}
\usepackage{gensymb}
\usepackage{siunitx}
\usepackage[most]{tcolorbox}
\usepackage{amsmath}
\usepackage{enumitem} 
\usepackage{amsmath}
\usepackage{amssymb}
\usepackage{mathtools}
\usepackage{float}
\usepackage{parskip}
\usepackage{enumitem}
\usepackage{amsthm}
\usepackage{colortbl}
\usepackage{hyperref}
\usepackage{natbib}
\usepackage{graphicx}
\usepackage[svgnames,dvipsnames]{xcolor} 
\usepackage{minted}
\usepackage{tikz}
\usetikzlibrary{shapes.geometric, arrows.meta, positioning, calc}
\tikzstyle{node} = [rectangle, rounded corners, minimum width=2cm, minimum height=1cm, text centered, draw=black, fill=Grey!10]
\tikzstyle{arrow} = [thick,$\rightarrow$,>=stealth]
\usepackage{bm}
\definecolor{lighttransparencyyellow}{HTML}{FFFFCC} 

\definecolor{Link}{rgb}{0.875,0.533,0}

\hypersetup{
    colorlinks=true, 
    linkcolor=Link, 
    urlcolor=Link, 
    citecolor=black, 
}
\definecolor{PastelGreen}{RGB}{84, 145, 84}
\definecolor{PastelRed}{RGB}{247, 202, 201}
\definecolor{PastelBlue}{RGB}{65, 125, 175}

\title{Simulating the perfect mismatch: How looking away while driving causes front-to-rear crashes}

\author{
Julian F. Schumann$^*$, 
Ran Wei$^*$, 
Daphne Cornelisse, 
Trent Victor, 
Johan Engström 
}

\begin{document}

\maketitle

\begin{center}
\section*{Abstract}
Taking the eyes off the forward roadway while driving is known as one of the key causal factors behind road crashes, in particular front-to-rear (F2R) crashes where a following vehicle hits a braking or stopped lead vehicle in the rear. Previous empirical work using naturalistic driving data has shown that one key mechanism by which off-road glances cause F2R crashes is a mismatch between the drivers’ expectation of how a traffic situation will develop, and how it actually plays out, leading the following driver to look away from the road ahead at precisely the wrong moment, that is, just before the lead vehicle starts braking. This mechanism, known as the ``perfect mismatch", is relatively well understood conceptually but has so far not been modeled computationally. In this paper, starting from existing human driving behavior models based on active inference, we propose a computational model of the perfect mismatch mechanism. We show in simulation that the model is able to reproduce the key behavioral patterns associated with the perfect mismatch phenomenon observed in the literature, thus offering a precise computational account of the perfect mismatch phenomenon. We discuss the relationship between our active inference-based model and traditional theoretical accounts of goal-driven visual behavior and suggest some directions toward a general, active-inference-based, computational model of visually guided action in driving.

\end{center}

\section{Introduction}

Vision plays a key role in driving, both for guiding vehicle control~\cite{land1994we,wann2000you} and for detecting critical hazards~\cite{underwood2007visual}. Taking the eyes off the forward roadway has consistently been shown to increase the risk of crashes and near-crashes~\cite{liang2012dangerous, klauer2006impact, victor2015analysis}. Such off-road glances may be related to both driving-related activities (e.g., scanning for traffic at an intersection or checking the rear view mirrors) and secondary, non-driving related, tasks (e.g., operating the in-vehicle infotainment system or texting on a cell phone) often referred to as visual distraction.  

In managing multiple visual tasks while driving, drivers engage in \emph{visual time sharing}, which represents an adaptive tradeoff between obtaining visual information needed to guide vehicle control and performing a secondary task. This typically involves a pattern of shifting the gaze back and forth between road ahead and other visual targets associated with different driving- or non-driving-related tasks. There exists a large body of literature on visual time sharing in driving, in particular related to visual distraction (secondary tasks). Existing studies have consistently found a number of behavioral effects of visual time sharing on driving performance and behavior. First, performing a visual secondary task while driving has been shown to impair object and event detection, for example responses to a braking lead vehicle~\cite{lee2002collision} or to other safety-relevant events~\cite{horrey2006modeling, greenberg2003driver, angell2006driver}. Second, visual time sharing typically leads to impaired vehicle control measured in terms of increased lateral control variability~\cite{greenberg2003driver,zwahlen1988safety,ostlund2005driving,engstrom2005effects,horrey2009dissociation,merat2008effect,mcdonald2020classification}, which is often associated with a higher frequency and magnitude of steering actions to correct for the lateral control errors~\cite{engstrom2005effects,markkula2006steering}. Third, visual time sharing is typically associated with compensatory behaviors to reduce the visual demand of controlling the vehicle such as slowing down~\cite{engstrom2005effects,merat2008effect,antin1990evaluation} and increasing the following distance to a lead vehicle~\cite{merat2008effect}. 

Other studies have looked at the opposite effect, that is, how visual time sharing behavior is affected by changes in driving demand. These studies have found that increased driving demand typically leads drivers to allocate more visual attention to the road~\cite{senders1967attentional,tivesten2014driving,van1998strategic}; for example, Victor et al~\cite{victor2005sensitivity} found that drivers time sharing between driving and a visual secondary task adopted significantly shorter off-road glances when driving in curves compared to straight road sections, as well as a trend for more frequent off-road glances in curves. 

In general, these studies indicate that human drivers regulate their behavior to strike a balance between obtaining visual information required for the secondary tasks and maintaining driving demand at an acceptable level. Importantly, this adaptive behavior depends on the driving context (e.g., to what extent slowing down is a feasible option) and the driver's motivations for performing the secondary task (e.g., an urge to read a text message of strong personal significance~\cite{van1998strategic, summala2007towards}).

Yet other studies have focused on understanding the role of off-road (or, more correctly, off-path~\cite{victor2015analysis}) glances in naturalistic crash and near crash data~\cite{victor2015analysis,eriksdottir2017perfect}. These studies have focused on front-to-rear (F2R) conflicts, which constitute a large fraction of road crashes, where visual behavior is known to play a central role. These studies, along with earlier work on visual behavior in naturalistic non-conflict driving~\cite{tijerina2005eye}, suggest that many F2R crashes happen due to a \emph{mismatch} between the driver's expectations on how a traffic situation will develop, and how it actually plays out, where the temporal alignment between off-path glances and the development of a hazardous traffic situation strongly determines the outcome in terms of a crash versus a close escape (near crash). For example, if a following driver strongly expects that the lead vehicle is going to continue ahead at an intersection, they may feel safe to take their eyes off the road to scan for oncoming traffic. If the lead vehicle then brakes unexpectedly, the response of the following driver may be severely delayed if the lead vehicle's braking coincides with the off-road glance and the visual information signaling the hazard (brake lights and the optical expansion of the lead vehicle, looming) occurs outside the following driver's field of view (or is masked by a saccade and/or a blink~\cite{mack1998inattentional}). Thus, the likelihood of a crash outcome depends critically on the temporal alignment between the last glance away from the road prior to the crash and changes in the kinematics of the lead vehicle, such as sudden, unexpected, braking during this last glance (see Figure 7.9 in Victor et al.~\cite{victor2015analysis} for an example). This general explanation for how visual behavior causes F2R crashes is referred to as the \emph{perfect mismatch hypothesis}~\cite{victor2015analysis}.  

Victor et al.~\cite{victor2015analysis}, analyzing naturalistic F2R crashes and near crashes in the SHRP2 dataset, found several consistent behavioral patterns supporting the perfect mismatch hypothesis. First, F2R crashes were usually preceded by longer last off-path glances than near-crashes. Second, in crashes, the urgency of the situation, quantified as the inverse time-to-collision (inverse TTC), increased more rapidly during the final glance away from the road compared to near crashes. As a result, the duration of the last off-path glance and the rate of change in urgency interact in determining crash likelihood: short glances away from the road require a rapid deterioration of the situation to result in a crash, whereas longer glances can lead to crashes even when the change in kinematics is less severe. Finally, once drivers return their gaze to the road, their response time and response (longitudinal acceleration and jerk) magnitude depend strongly on the urgency of the situation at the end of the last glance~\cite{victor2015analysis,markkula2016farewell}. These results were later replicated by Eriksdottir et al.~\cite{eriksdottir2017perfect} for naturalistic crash and near crash data collected from a commercial onboard safety monitoring system. 

The cognitive processes underlying visual time sharing in driving and their relation to crash causation, are relatively well understood at a conceptual level. Existing theories of visual attention and visual behavior traditionally make a general distinction between \emph{top-down} and \emph{bottom-up} driven processes~\cite{corbetta2002control}. Top-down visual behavior is driven endogenously by the agent's goals and expectations where a key role of vision is to guide action based on how the situation is expected to play out~\cite{hayhoe2005eye,hayhoe2017vision}. By contrast, the role of bottom-up visual processes is to redirect visual attention to relevant parts of the scene when expectations fail (e.g., a surprising movement), as primarily driven by stimulus saliency~\cite{itti2000saliency,itti2005models}. This distinction is also commonly applied in traffic psychology~\cite{summala2000top}.

Classical work by Land and Hayhoe~\cite{land1997knowledge,land2001ways} on visually guided action demonstrated that gaze in everyday tasks such as driving, playing table tennis, reading music or making tea is driven by the specific task goals at hand, where gaze is allocated proactively to obtain specific information needed to perform the task~\cite{land1997knowledge,land2001ways}. More recent modeling work in this tradition has suggested that a key role of these proactive, task-specific, glances is to reduce \emph{uncertainty} about task-relevant states of the world in order to unblock potentially valuable actions~\cite{sprague2003eye,hayhoe2005eye,hayhoe2017vision}; see Marigold~\cite{marigold2026and} for a recent review. For example, a mirror check is typically required before changing lanes to reduce uncertainty in the belief about potential vehicles in the adjacent lane before overtaking. Similarly, during visual time sharing with a secondary task, uncertainty about the position of the own vehicle relative to the road and the presence of potential obstacles (such as other road users), builds up, requiring intermittent visual sampling of the forward roadway to reduce the uncertainty~\cite{senders1967attentional, pekkanen2018computational, johnson2014predicting, engstrom2024resolving}. 

This role of glances in reducing uncertainty about task-relevant states aligns well with the perfect mismatch hypothesis for the genesis of F2R crashes outlined above: As demonstrated empirically by Tijerina et al.~\cite{tijerina2005eye}, drivers in a car following situation typically look away from the road only when they experience the situation to be stable and predictable (i.e., low uncertainty), which put them at risk if the lead vehicle brakes suddenly and unexpectedly. 

However, computational models of these phenomena are rare and typically use the artificial visual occlusion task as a proxy for visual sampling, rather than modeling visual behavior directly \emph{per se}~\cite{senders1967attentional, pekkanen2018computational}. The few existing computational models of visual behavior in driving (e.g.,~\cite{johnson2014predicting}) typically focus specifically on visual time sharing behavior and lack integration into a broader computational framework for road user behavior modeling. 

As we have proposed in a series of existing publications~\cite{engstrom2024resolving, schumann2025active,schumann2026resolving}, \emph{active inference}~\cite{friston_active_2017,parr_active_2022} may serve as a general computational framework for road user behavior modeling. Specifically, Engström et al.~\cite{engstrom2024resolving} proposed a computational model of driver visual time-sharing based on active inference. In this model, agents maintain beliefs (expectations) about how the current situation will develop in the (near) future, partly as a consequence of their own actions, where the beliefs/expectations are subject to varying degrees of uncertainty. Based on these beliefs, the agent chooses policies (sequences of actions, including both steering / acceleration and gaze actions) that (1) bring about future observations that are consistent with those preferred by the agent (yielding pragmatic value) and/or (2) obtain information that resolve task-relevant uncertainty in the agent's own beliefs (yielding epistemic value). This offers a computational framework for modeling top-down, action-driven, gaze behavior in everyday tasks like driving. 

In active inference, maximizing pragmatic and epistemic value entails minimizing~\emph{expected free energy} (EFE;~\cite{friston_active_2017,parr_active_2022}). Hence, in this framework, drivers' visual time sharing can be generally understood as EFE minimization, that is, the joint maximization of pragmatic and epistemic value, which can also be interpreted in terms of the exploitation-exploration tradeoff~\cite{friston_active_2017,parr_active_2022}. Thus, in a situation where the driver has a high certainty of how the traffic situation will play out, they will tend to focus on exploiting pragmatic value (perceived utility associated with the current task; e.g., changing lane, reading a text message). By contrast, in a situation where the driver is uncertain about how the current situation will evolve (e.g., they are unsure if the there is a vehicle in the adjacent lane, or whether they have drifted laterally in the lane while looking away) they will tend to engage in exploratory actions, yielding epistemic value, in order to obtain more information to resolve the uncertainty (e.g., checking mirrors or looking back to the road). 

Thus, in this model, glances away from the road toward a secondary task are driven by pragmatic value (perceived utility), such as the desire to complete the secondary task. In contrast, glances back to the forward path are driven by epistemic value, here representing the need to reduce uncertainty about the driver’s own kinematic state (e.g., the own vehicle's lateral position in the lane) and the state of the driving environment (e.g., the location of other vehicles), which increases while the driver’s gaze is directed away from the road. Importantly, the rate at which uncertainty grows during glances away from the road depends on the driver’s internal (generative) world model, reflecting their expectations about how the driving scenario will evolve.

As shown by Engström et al.~\cite{engstrom2024resolving}, simulations based on this model generally reproduced the adaptive tradeoffs observed during visual time sharing in the driving behavior literature (reviewed above). In particular, the model accounted for the reduction of off-path glance durations under increased driving task demand~\cite{victor2005sensitivity} (e.g., reduced lane width) and reproduced characteristic changes in driving performance associated with visual distraction (i.e., reduced speed, increased lane position variation and increased frequency of steering corrections).

However, this initial visual time sharing model~\cite{engstrom2024resolving} focused on non-conflict driving in a highly simplified scenario without any other road users present. Schumann et al.~\cite{schumann2025active} extended this active inference-based framework toward a more comprehensive simulated driver agent capable of reproducing human collision-avoidance behavior in traffic conflict scenarios. However, this model did not account for visual behavior. 

In this paper, building on these two earlier models, we present a model of visual time sharing behavior in the context of F2R conflict scenarios and demonstrate how it can provide a computational account of the perfect mismatch hypothesis discussed above~\cite{victor2015analysis, eriksdottir2017perfect}, thus offering a concrete mechanistic explanation for the genesis of many F2R crashes. In particular, we show how this computational model is able to account for the key main empirical findings related to the perfect mismatch hypothesis reviewed above~\cite{victor2015analysis,eriksdottir2017perfect}.

\section{Methods}
The present model of visual time sharing and the perfect mismatch mechanism builds on the general active inference framework for driver behavior modeling described in~\cite{engstrom2024resolving,schumann2025active}. In active inference, sentient agents~\cite{friston_life_2013,friston_active_2017, parr_active_2022} act so as to minimize surprise in their interactions with the environment. To minimize surprise in practice, agents minimize \emph{free energy}, which provides an upper bound on surprise~\cite{friston_free_2010}. This minimization involves both perception, where the agent updates its beliefs to align better with the world state, given incoming observations, by minimizing the \emph{variational free energy}, and action, where the agent selects \emph{policies} (sequences of actions) to align the world state with its current beliefs, through minimizing \emph{expected free energy}. Importantly, agents do not have direct access to the true environmental dynamics (the \emph{generative process}), but instead rely on an internal approximation thereof (the \emph{generative model}). 

Our starting point is the collision avoidance behavior model described in Schumann et al.~\cite{schumann2025active}, which models evasive maneuvering (braking, steering and/or accelerating) in urgent traffic conflicts. In this context, evasive maneuver selection is primarily driven by the pragmatic value component of EFE, which entails behaving in a way that yields observations that are preferred by the agent (avoiding collisions, keeping the vehicle on the road and in the lane, minimizing harsh accelerations, and keeping the speed close to the speed limit when possible). To model visual time sharing, we extend the model~\cite{schumann2025active} with the model of visual behavior originally described in Engström et al.~\cite{engstrom2024resolving}, which we further develop to account for more complex traffic scenarios with surrounding agents. In this model, visual time sharing is seen as driven by the balancing of epistemic and pragmatic value when minimizing EFE. More specifically, the model attempts to balance between the perceived utility of performing a secondary task and the need to intermittently resolve uncertainty about the situation on the road to maintain perceived safety at an acceptable level. The next section introduces the basic principles of the collision avoidance model~\cite{schumann2025active} which is then followed by a description of the extended visual behavior model.

\subsection{Modeling human driver collision avoidance behavior as active inference}
This section provides an overview of the implementation of the original collision avoidance active inference model in~\cite{schumann2025active}. The agent's internal \emph{generative model} of the world operates on states $\bm{s}$ that represent the inferred state of the environment. The agent maintains a stochastic belief $q(\bm{s})$ over these states but it has no access to the true world state. The agent updates this belief based on observations $\bm{o}$ according to an observation probability $p(\bm{o} \mid \bm{s})$. 
The agent evolves its belief under an action $\bm{a}$ based on the transition function $p(\bm{s}' \mid \bm{s}, \bm{a})$, which represents the agent's approximation of the world's dynamics. This transition is factorized into a kinematic component $p_0(\bm{s}' \mid \bm{s}, \bm{a})$ (based on a kinematic bicycle model), representing the agent's understanding of physically plausible dynamics, and a \emph{normative likelihood} component $\breve{p}_n(\bm{s}')$, representing \emph{normative expectations} that other road users will adhere to established traffic norms~\cite{bicchieri2016norms}, such as keeping within their lane unless signaling otherwise. 
Specifically, for a currently norm-compliant agent, the normative likelihood limits the noise introduced by the kinematic transition function by biasing the model's beliefs toward states that facilitate future norm compliance. In contrast, when an agent violates normative expectations, the constraint imposed by the normative likelihood weakens, allowing potentially the full kinematic transition noise to propagate into the state transition function, thereby increasing transition uncertainty. 
In addition, the agent is equipped with a preference prior $p(\bm{o})$, which encodes desirable outcomes in observation space.

In the time-discrete model, inference and action selection proceed iteratively based on the following process:
\begin{enumerate}
    \item \textbf{Belief updating.}  
    At each time step $t$, the agent propagates its previous belief $q(\bm{s}_{t-1})$ through the transition model $p(\bm{s}_t \mid \bm{s}_{t-1}, \bm{a}_{t-1})$ conditioned on the previously executed action $\bm{a}_{t-1}$, forming a predictive belief over current states within the generative model. This predicted belief -- given an incoming observation $\bm{o}_t$ -- is then updated using Bayesian inference, where the observation probability $p(\bm{o}_t \mid \bm{s}_t)$ represents the likelihood. This process yields the posterior belief $q(\bm{s}_t)$.

    \item \textbf{Policy propagation.}  
    The agent evaluates candidate policies $\bm{\pi} = \bm{a}_{t:t+H-1}$ (i.e., sequences of future actions over a finite horizon $H$, where $H$ is typically set to a value between 4-6 seconds). For each policy, it recursively propagates predicted beliefs $\widetilde{q}(\bm{s}\vert \bm{\pi})$ forward using the transition model, similarly to the belief update above.

    \item \textbf{Policy selection.}  
    Each policy is evaluated using expected free energy $G$, which can be defined as~\cite{friston_active_2017,parr_active_2022}
    \begin{equation}
        G(\bm{\pi}) = -\sum\limits_{\tau} \underbrace{\mathbb{E}_{\widetilde{q}\left(\bm{s}_\tau \vert \bm{\pi}\right)}\mathbb{E}_{p\left(\bm{o}_{\tau}\mid\bm{s}_\tau\right)} \ln\left(\vphantom{\mathbb{E}_{\widetilde{q}\left(\bm{s}_{\tau}\vert \bm{\pi}\right)}}p\left(\bm{o}_{\tau}\right)\right)}_{\text{Pragmatic value}} + \underbrace{ \overbrace{\mathcal{H}\left(\mathbb{E}_{\widetilde{q}\left(\bm{s}_{\tau}\vert \bm{\pi}\right)} p\left(\bm{o}_{\tau}\mid \bm{s}_{\tau}\right)\right)}^{\text{Posterior predictive entropy}}  - \overbrace{\mathbb{E}_{\widetilde{q}\left(\bm{s}_{\tau}\vert \bm{\pi})\right)} \mathcal{H}\left(\vphantom{\mathbb{E}_{\widetilde{q}\left(\bm{s}_{\tau}\vert \bm{\pi}\right)}}p\left(\bm{o}_{\tau}\mid \bm{s}_{\tau}\right)\right)}^{\text{Expected Ambiguity}}}_{\text{Epistemic value}} \,.
    \end{equation}
    This combines the \emph{pragmatic value}, reflecting alignment of predicted observations with the preference prior $p(\bm{o})$, and \emph{epistemic value}, reflecting the expected information gain under the predicted beliefs $\widetilde{q}(\bm{s}\vert \bm{\pi})$. In this way, action simultaneously supports goal-directed behavior and information gathering. 
    
    The epistemic value can be further decomposed into the difference between \emph{posterior predictive entropy} (PPE) and \emph{expected ambiguity} (EA)~\cite{friston_active_2017, parr_active_2022, engstrom2024resolving}. The PPE represents the uncertainty about future observations associated with a given policy. Concretely, a high PPE is associated with a diverse range of possible future observations, providing a greater potential for information gain (observations would carry no information if the agent were certain about the future state). By contrast, EA captures the average uncertainty in the predicted observations conditioned on a predicted state (i.e., how much information can we can expect to gain from an observation of that state). Intuitively, this term discounts epistemic value in situations where the inferred states themselves do not generate informative observations (for example, due to occlusion, darkness, or otherwise degraded sensing conditions).
    The agent selects the policy that minimizes this expected free energy.

    \item \textbf{Surprise accumulation.}  
    Policy optimization is conditioned on evidence accumulation to produce realistic human response times. Full re-planning of the whole policy is triggered only when accumulated evidence for surprising (i.e., suboptimal according to the preference prior $p(\bm{o})$) outcomes exceeds a threshold. Otherwise, the previously selected policy is retained and extended by optimizing the last action in the planning window incrementally.

    \item \textbf{Action execution.}  
    The first action of the selected policy is executed in the environment, thereby influencing the generative process, which updates its true world state and generates new observations $\bm{o}$, closing the perception-action loop.
\end{enumerate}
A detailed mathematical implementation of this model can be found in Appendix~\ref{app:original_model}.

\subsection{Modeling visual behavior}\label{sec:Model_change}

Our proposed visual behavior model, based on~\cite{engstrom2024resolving}, is built on top of the collision avoidance model described in the previous section~\cite{schumann2025active} with a largely unchanged \emph{generative model} and preference priors. The key modification is the introduction of a glance action and its impact on the observability of other agents.

As discussed above, during visual time sharing, off-road glances (e.g., towards a mobile phone) can be seen as driven by pragmatic value (e.g., the perceived utility of reading a text message) while on-road glances are motivated by a desire to reduce uncertainty about the current traffic environment~\cite{senders1967attentional, johnson2014predicting, pekkanen2018computational} in order to enable the off-road glances. In the active inference framework, this uncertainty is represented by the entropy of the agent’s belief about current state $q(\bm{s})$~\cite{engstrom2024resolving}. 
As outlined above, the epistemic value depends on two factors (PPE and EA). Importantly, actions that yield no informative observations from the traffic environment (i.e., observations become independent of the current belief with $p(\bm{o}|\bm{s}) \rightarrow p(\bm{o})$\footnote{Here, $p(\bm{o})$ does not refer to the preference prior.}) such as off-road glances in the present model, therefore, have zero epistemic value~\cite{parr_active_2022}. Conversely, information-seeking actions are epistemically valuable when they are expected to induce diverse future observations (high PPE) while targeting states that generate reliable sensory evidence (low EA).

In our model, we assume that the observation noise characteristics of on-road glances and, therefore, the associated EA does not change substantially. Consequently, the epistemic value of on-road glances is driven predominantly by how much uncertainty in the belief over states they allow the agent to resolve (i.e., the PPE). A policy involving on-road glances is therefore more likely to be selected if it yields higher PPE, which in turn increases epistemic value and reduces expected free energy.

In our model, off-road glances are driven solely by the agent's perceived utility of performing a hypothetical visual secondary task, represented in terms of pragmatic value. High pragmatic value of off-road glances may, for example, be due to the driver feeling an urge to send a text message on their phone. Similar to Engström et al.~\cite{engstrom2024resolving}, we are modeling the visual secondary task at a high level of abstraction (i.e., by associating off-road glances with pragmatic value) without representing any specific characteristics of the secondary task (e.g., the human-machine interface and the location of the display relative to the road or the task content). Theoretically, with a more detailed secondary task representation, off-road glances may also be partly driven by epistemic value (as they could yield novel information that may resolve uncertainty related to the secondary task). However, in the current model they are purely driven by pragmatic value, conceptually representing the desire to perform the secondary task.

Additionally, in the current model we do not account for peripheral vision, assuming that during off-road glances, no information about the surrounding traffic situation is available (i.e., conceptually, off-road glances are assumed to be directed towards a location at a high visual eccentricity relative to the forward roadway).

Another simplification of the model is that we do not attempt to represent the mechanisms determining the duration of on-road glances, such as the dynamics underlying the extraction of relevant information from the environment (where the perception time may depend -- among other things -- on the complexity of the visual input or visibility constraints). Thus, similar to Engström et al.~\cite{engstrom2024resolving}, we assume that the information needed for the model to update its belief can always be extracted during a single $\SI{200}{ms}$ simulation time step.

In practice, glance behavior is implemented through the following modifications to the original collision avoidance model~\cite{schumann2025active} (a detailed mathematical description is provided in Appendix~\ref{app:glance_behavior}):
\begin{itemize}
    \item We augment both the action ($\bm{a}$) space and the state ($\bm{s}$) space with a binary glance variable $r$ (on-road: $r=1$, off-road: $r=0$). We assume that the current glance state is equal to the previously executed glance action.
    
    \item We modify the observation model $p(\bm{o}\mid \bm{s})$, assumed to be Gaussian. Concretely, we set the observation variance for the surrounding agents' states to approach infinity during off-road glances. This renders observations uninformative about those states (i.e., EA equals zero), as all belief states become equally likely given such observation, and no information can be gained. Consequently, off-road glances will have no epistemic value~\cite{parr_active_2022}.
    
    \item We modify the preference prior to associate off-road glances with pragmatic value. As discussed above, this represents the intrinsic or task-related preference for diverting visual attention to a secondary task (e.g., phone use) during visual time-sharing. This is implemented by the fixed pragmatic cost $g_r < 0$ which is added during on-road glances. The smaller $g_r$, the higher the agent's preference is for the secondary task.

    \item We decouple gaze policy selection from kinematic policy selection by re-planning the glance action $r$ at every timestep. Thus, whereas kinematic policies are re-planned intermittently based on accumulated surprise~\cite{schumann2025active}, gaze decisions depend directly on the current uncertainty in the agent’s beliefs and are therefore updated at each timestep. This choice is driven by the unsophisticated inference nature of our model (see Section~\ref{sec:discussion} for a more detailed discussion), which prevents the construction of proactive gaze policies extending into the future.
\end{itemize}
A mathematical analysis showing that this implementation is consistent with the theoretical interpretation (i.e., off-road glances yield no epistemic value, while epistemic value for on-road glances is driven by PPE) is provided in Appendix~\ref{App:Epistemic_value}.

The uncertainty that drives on-road glances is induced by noise in the state transition function. As shown in Appendix~\ref{app:noise_calculation}, increasing transition noise (variance) accelerates uncertainty accumulation in the agent’s belief. In a visual time-sharing task with fixed pragmatic cost $g_r$, on-road glances become preferable once their epistemic value exceeds this cost. Consequently, higher transition noise leads to faster growth of uncertainty (and the corresponding epistemic value of on-road glances) and, consequently, earlier on-road glances, which results in an overall shorter average off-road glance duration. In Engström et al.~\cite{engstrom2024resolving}, which modeled visual time sharing in scenarios with just the modeled agent (i.e., no other traffic was present), the transition noise consisted solely of steering noise, leading to uncertainty in the modeled agent's lateral position on the road. However, in the current model, the transition noise was related to the behavior of a lead vehicle (while the steering noise was not included for simplicity).

In general, transition noise is low as long as the agent believes itself to be in a predictable environment where other agents act according to normative expectations, facilitating long off-road glances (see Appendix~\ref{app:norm_influence} for how this is driven by the normative likelihood $\breve{p}_n$). Importantly, this belief is not affected by unobserved events in the real world. Consequently, the agent determines the timing of its next on-road glance based on its belief about how the world (and the growing uncertainty in the agent's belief about it) would have developed under the assumption other road users behave as expected. This can create an extended period during which the agent’s beliefs (e.g., that the lead vehicle will continue ahead) increasingly diverge from the true state of the world (e.g., the lead vehicle is unexpectedly braking). This discrepancy between the following (modeled) driver’s belief, based on expectations formed prior to the off-road glance, and events occurring during the off-road glance provides the key mechanism by which the model captures the perfect mismatch hypothesis as an explanation for a major portion of front-to-rear crashes~\cite{victor2015analysis,eriksdottir2017perfect}.

\subsection{Simulation experiments}
In this section, we describe the SHRP2 human data~\cite{victor2015analysis} which we use as baseline for model comparison, discuss our simulation setup, and present the metrics used for comparing our model and the human data.

\subsubsection{Data}\label{sec:Dataset}
The SHRP2 naturalistic driving dataset consists of continuous driving data from over $3100$ participant drivers across approximately $5.4$ million trips and $35$ million vehicle miles. Vehicles were instrumented with a standardized Data Acquisition System (DAS) including an interior face view for capturing driver eye glances.
From this repository, Victor et al.~\cite{victor2015analysis} extracted a dedicated dataset of F2R lead-vehicle conflict scenarios. Frame-by-frame manual human video reduction was conducted to code driver eye glance locations and precise glance timing relative to the kinematic development of the conflict. The resulting dataset contained $257$ F2R safety-critical events (SCEs), consisting of $46$ crashes and $211$ near-crashes (events where a rapid evasive steering or braking maneuver successfully averted an impact).

The glance distributions from SHRP2 crashes and near-crashes provide the baseline ground truth against which our active inference agent's simulated visual time-sharing and collision avoidance performance are compared. 
Specifically, the key goal of the present study was to investigate the extent to which our model was able to reproduce the behavioral patterns observed in~\cite{victor2015analysis} indicative of the perfect mismatch mechanism, as further described below.

\subsubsection{Simulation}\label{sec:simulation}

\begin{figure}
    \centering
    \begin{subfigure}[t]{0.9\textwidth}
        \centering
        \includegraphics[width=\linewidth]{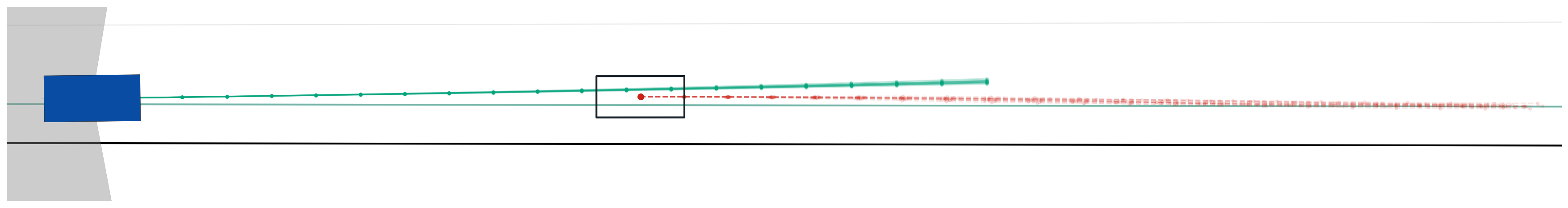}
        \caption{On-road glance}
        \label{fig:highway_scenario_on}
    \end{subfigure}
    
    \begin{subfigure}[t]{0.9\textwidth}
        \centering
        \includegraphics[width=\linewidth]{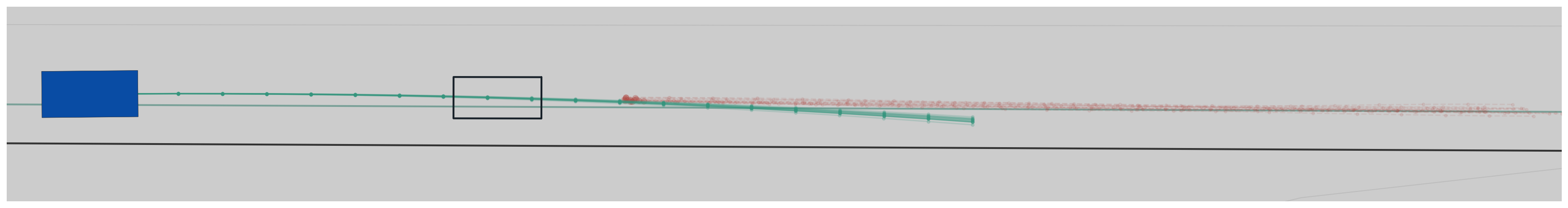}
        \caption{Off-road glance}
        \label{fig:highway_scenario_off}
    \end{subfigure}%
    \caption{Visualizations of the car following scenario with a single lead vehicle (white box) and the modeled ego vehicle (blue box). Red dotted lines extending forward from the lead vehicle represent its future trajectories predicted by the ego vehicle, while the green dotted lines show the ego vehicle's own future trajectory, conditioned on its currently selected, deterministic policy.  for 20 future time steps (i.e., the next $\SI{4}{s}$). The gray shadow in each plot represent the unobservable area outside the driver's field of view, depending on the modeled agents glance state. \textbf{a}) The ego agent is gazing on-road, so everything in its field of view (80 degrees to each side of the centerline) is observable. This includes the leading agent, which results in an accurate belief about its current state. \textbf{b}) The ego agent has been gazing off-road for an extended period, during which the lead vehicle has initiated braking. As the leading agent is not observed, the ego agent was unable to update its belief accordingly. This results in a substantial divergence between the actual position of the leading agent (grey box) and the ego agent's belief about the agent's current position and its predicted trajectory (red lines).} 
    \label{fig:highway_scenario}
\end{figure}

We implemented our model in a simulated car following scenario based on a real front-to-rear (lead vehicle braking) scenario recorded from Waymo driving logs (Figure~\ref{fig:highway_scenario}), where the model was applied to the following vehicle (i.e., the responder). The original scenario took place on a straight surface street with a speed limit of 25 miles per hour ($\SI{11.2}{ms^{-1}}$). Both the modeled ego vehicle and the lead vehicle were driving near the speed limit with an starting headway distance of $\SI{28.6}{m}$ (implying a time gap of roughly $\SI{2.6}{s}$, which stayed roughly constant until the start of the conflict). At $\SI{6}{s}$ into the scenario, the lead vehicle (the initiator) braked with an acceleration of $\SI{-3}{ms^{-2}}$ and reached a stop at $\SI{13}{s}$ which caused an F2R conflict with the following vehicle (the responder). 

We removed all other vehicles from the original scenario to focus only on the front-to-rear conflict. To generate a wider variety of F2R conflicts with various degrees of urgency, we varied the lead vehicle braking initiation times between $\SI{5}{s}$ and $\SI{6}{s}$ and lead vehicle braking magnitudes between $\SI{-3}{m.s^{-2}}$ and $\SI{-8}{m.s^{-2}}$. We used a constant braking profile for the lead vehicle (without jerk limits, allowing for instantaneous changes in deceleration magnitude) regardless of ego behavior: once it started braking, it maintained the same deceleration until it reached zero speed, at which point it stopped braking. The model's cost of leaving the lane was artificially increased to prevent swerving maneuvers, thus emulating single lane traffic where braking was the only possible evasive maneuver. The simulation updates at a time interval of $\SI{0.2}{s}$. Overall, we generated 18 different settings, each running with 30 random seeds. As we aim to reproduce the perfect mismatch phenomena reported by Victor et al.~\cite{victor2015analysis}, without reproducing the scenario kinematics distribution exactly, we assumed this would induce sufficient variation. Specifically, given a lack of access to the specific data, we did not vary the underlying variances in initial distance, or the velocity of the two agents. Importantly, our assumption of the leading agent always braking until coming to a standstill is not representative of the SHRP2 dataset either. Consequently, quantitative deviations between model simulations and the recorded data are expected and our goal was to reproduce the general patterns of results observed in the literature.

\subsubsection{Metrics}
\begin{figure}
    \centering
    \includegraphics[]{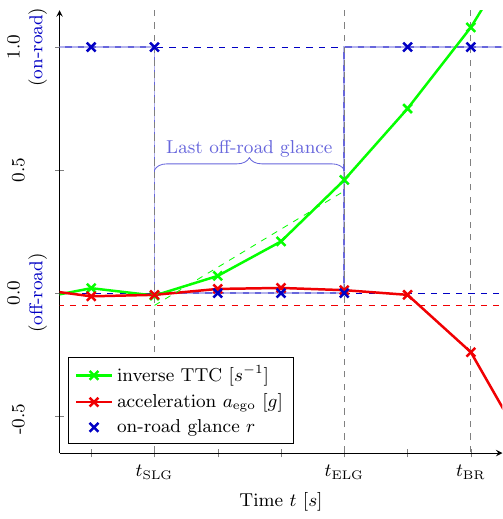}
    \caption{Definition of key metrics used in the present analysis. We define the last off-road glance duration $T = t_{\text{ELG}} - t_{\text{SLG}}$ as the difference between the end of the last glance $t_{\text{ELG}}$ (i.e., the last timestep with $r=0$; first vertical dashed line) and the start of the last glance $t_{\text{SLG}}$ (i.e., the last timestep before the off-road glance with $r=1$; second vertical dashed line). Furthermore, we define the brake reaction time as $T_{\text{BR}} = t_{\text{BR}} - t_{\text{ELG}}$, where $t_{\text{BR}}$ (third vertical dashed line) is the first timestep where $a < \SI{-0.5}{m.s^{-2}} \approx 0.051g$ (the dashed red line; note that the $y$ axis is in $g$). The green dashed line illustrates the inverse TTC change rate, resulting from linear regression over the inverse TTC during the last off-road glance.}
    \label{fig:metrics}
\end{figure}
We measure the performance of our model using primarily three metrics. We define off-road glance duration similarly as in Victor et al.~\cite{victor2015analysis}, where a glance was generally defined based on the time from the moment at which the direction of gaze moves toward an area of interest to the moment it moves away from it. A glance consists of transition time toward a target plus the subsequent dwell time on that target (ISO 15007~\cite{iso15007}, see Figure~\ref{fig:metrics}).

We also use inverse time-to-collision (inverse TTC) to quantify the kinematic urgency of the conflict, which is the ratio between the relative speed and the bumper-to-bumper distance between ego and the lead vehicle. We define the ego vehicle's response onset time as the time frame at which ego acceleration first has decreased below $\SI{-0.5}{m.s^{-2}}$ in order to avoid collision with the braking lead vehicle.

\section{Results}
In this section, we present simulation results reproducing human visual time sharing behavior in nominal (non-conflict) driving as well as the perfect mismatch phenomena~\cite{victor2015analysis,eriksdottir2017perfect}. Specifically we show that our simulation model is able to reproduce the key pattern of results reported by Victor et al.~\cite{victor2015analysis} and later replicated by Eiriksdottir et al.~\cite{eriksdottir2017perfect} reviewed above.

Initially, we validate the model mechanisms by showing that our model captures typical human off-road glance duration. We also use model ablations to demonstrate that our model implementation actually performs as intended.

\subsection{Non-conflict car following}
\begin{figure}[!htb]
    \centering
    \includegraphics[]{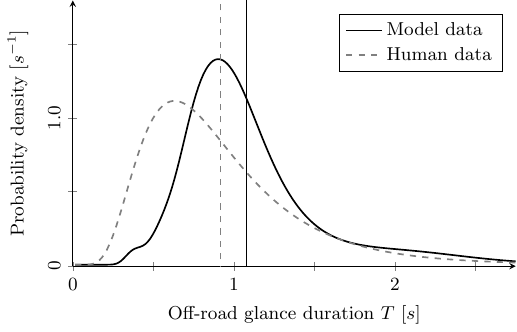}
    \caption{A comparison of the distribution of off-road glance duration when following a lead vehicle between our model (using norm-compliant deviation from the speed limit $\Delta v = \SI{2.5}{m.s^{-1}}$ and $g_r = -71.5$, with the density being generated using log-normal kernel density estimation with Silverman's rule of thumb~\cite{silverman2018density}) and human data~\cite{morando2018reference}. The Wasserstein distance between the two distributions is approximately $\SI{0.38}{s}$. The vertical lines show the respective expected values. The model data results from $540$ interactions with different random seeds running between $\SI{5}{s}$ and $\SI{6}{s}$ in each scenario. While it is not our goal to achieve a precise fit of the human distribution given the substantially higher homogeneity of our simulation scenarios (fixed initial velocity and time-gap), the model distribution does reproduce the log-normal shape and long tail characteristics of human data and reasonable central tendency to validate subsequent simulations.}
    \label{fig:human_comparison}
\end{figure}

We first validate the visual behavior mechanism using the nominal (non-conflict) driving parts of the simulation scenarios, which corresponds to the 5 to 6 seconds before the lead vehicle initiated braking.
In Figure~\ref{fig:human_comparison}, we compare the off-road glance duration of our model to that of human drivers in non-conflict driving obtained from previous work by Morando et al.~\cite{morando2018reference}. The best model parameters (norm-compliant deviation from the speed limit $\Delta v = \SI{2.5}{m.s^{-1}}$ and the pragmatic cost for on-road glances of $g_r = -71.5$) were chosen using a grid based optimization minimizing the Wasserstein distance to human data. The figure shows that our model reproduces the key characteristic of the human glance distribution: a log-normal shape with a long tail. Furthermore, considering the lack of model scenario diversity compared to human data, the central tendency of the model distribution is calibrated sufficiently to the human distribution to provide a baseline for simulations in subsequent sections, with the difference in mean off-road glance duration between model and human being around $\SI{0.16}{s}$ (the difference between the vertical lines in Figure~\ref{fig:human_comparison}), which is lower than our model's simulation time discretizations of $\SI{0.2}{s}$.

\begin{figure}
    \centering
    \begin{subfigure}[t]{8cm}
        \centering
        \includegraphics[width=\linewidth]{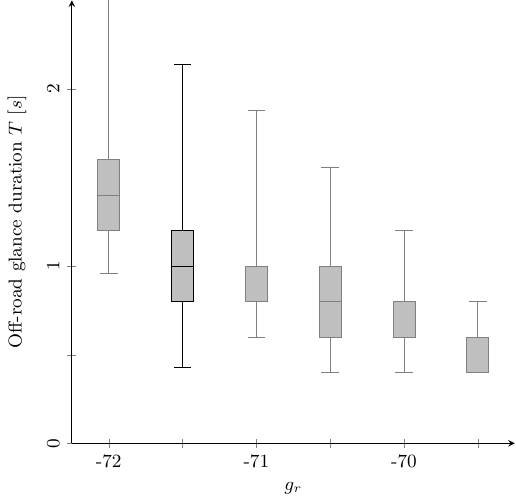}
        \caption{Box plots with the distribution of off-road glance duration, depending on the pragmatic cost of on-road glances $g_r$. For the normative velocity expectation, we use the boundary of $\Delta v = \SI{2.5}{m.s^{-1}}$.}
        \label{fig:sweep_distraction}
    \end{subfigure}%
    \hfill
    \begin{subfigure}[t]{8cm}
        \centering
        \includegraphics[width=\linewidth]{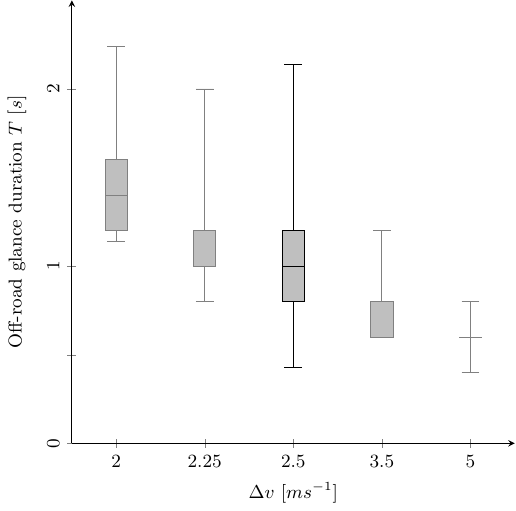}
        \caption{Box plots with the distribution of off-road glance duration, depending on the norm compliant speed variations $\Delta v$. The pragmatic cost of on-road glances is set to $g_r = -71.5$.}
        \label{fig:sweep_tolerance}
    \end{subfigure}%
    \caption{An overview of the influence of two model parameters on the glance behavior when following a lead vehicle, where the whiskers represent the 5th and 95th percentile, respectively. The results corresponding to the parameters used throughout this paper are highlighted with the black bounds. Each model state was run $10$ times with different random seeds running for $\SI{6}{s}$.} 
    \label{fig:sweep}
\end{figure}

Beyond matching human data, we validate that the model is indeed working as intended by ablating model parameters and confirming that the resulting changes in glance behavior match our theoretical analysis in Appendices~\ref{app:noise_calculation} and~\ref{app:norm_influence}. Specifically, we vary separately the pragmatic value of on-road glances $g_r$ and the speed norm violation tolerance $\Delta v$ (Equation~\eqref{eq:speed_tolerance}) in the norm conditioning component of the behavior predictor. Figure~\ref{fig:sweep_distraction} shows that increasing $g_r$ (i.e., reducing the incentive for the secondary task) decreases the off-road glance duration as expected. Meanwhile, Figure~\ref{fig:sweep_tolerance} shows that weakening the speed norm by increasing $\Delta v$ reduces off-road glance duration results (as we theorized) due to a faster build-up of uncertainty and, therefore, shorter off-road glances.

\subsection{Simulating the Perfect Mismatch}
\begin{figure}
    \centering
    \includegraphics[]{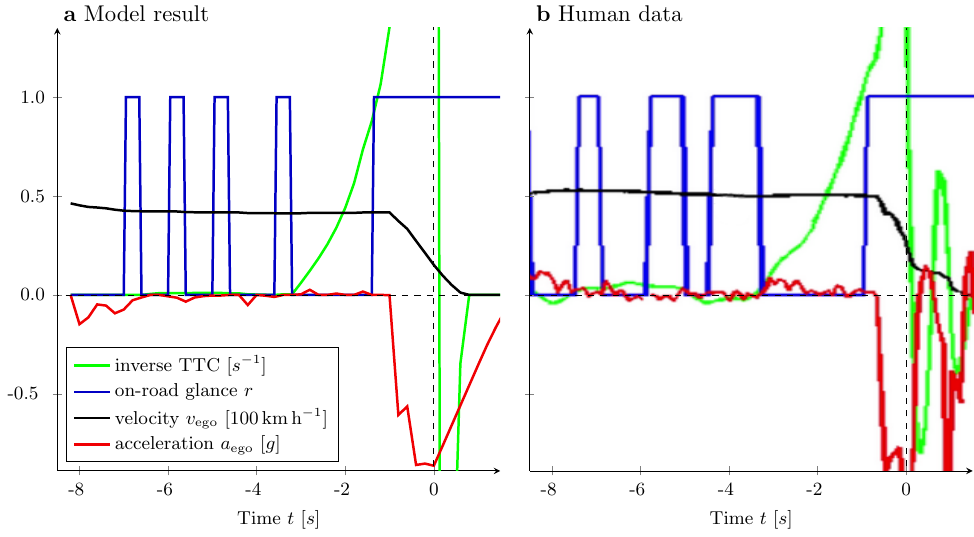}
    \caption{Examples of the glance behavior when following a suddenly braking lead vehicle with a crash occurring at $t=0$, for both the model and human data~\cite{victor2015analysis}. It should be noted that our model does not simulate impacts between vehicles, so compared to the human data, the crash does not corresponds to a sudden, excessive deceleration.}
    \label{fig:mismatch_example}
\end{figure}

In this section, we demonstrate how our model reproduces the perfect mismatch hypothesis~\cite{victor2015analysis,eriksdottir2017perfect}, which posits that rear-end crashes in car following scenarios are caused by a temporal misalignment of off-road glance in the following vehicle with a surprising braking maneuver by the lead vehicle.
Figure~\ref{fig:mismatch_example} presents an example of a crash resulting from such a ``perfect mismatch'' produced by our model (left panel) compared to the real-world example from Victor et al~\cite{victor2015analysis} (right panel). The model example was randomly chosen from a set of runs that resulted in a crash and have an inverse TTC at the end of the last off-road glance more than $\SI{0.8}{s^{-1}}$. This example  shows how the model captures the key aspects of the perfect mismatch phenomenon. Both human and model scenarios start with regular time sharing between on and off-road glances. Shortly after the beginning of a longer off-road glance, the lead vehicle initiates a hard braking maneuver (as seen by the rapid increase in inverse TTC). By the time the following ego agent's gaze returns to the road, the scenario urgency has increased substantially (to an inverse TTC larger than $\SI{1}{s^{-1}}$). Both human and model quickly attempted braking after the off-road glance, yet neither was able to avoid the crash.

In the following subsections, we present simulation results that replicate the empirical findings reported in~\cite{victor2015analysis,eriksdottir2017perfect}, and reviewed above, in support for the perfect mismatch hypothesis. To recap, the key empirical findings we seek to reproduce are:
\begin{itemize}
    \item The last off-road glance tends to be longer for crashes than for near crashes.
    \item The kinematic urgency is typically low at the onset of the last glance but increases strongly during the glance, with a stronger increase for crashes than for near crashes.
    \item Crashes can be produced by long glances even for slowly changing kinematics while short off-road glances require rapidly changing kinematics to produce crashes. This suggests an interaction between last glance duration and kinematic urgency with respect to crash production.
    \item The time for the driver to respond after looking back to the road (the end of the last glance, ELG) depends on the kinematic urgency at the ELG~\cite{markkula2016farewell}.
\end{itemize}

However, given the relatively simple simulation setup compared to the heterogeneous nature of the original dataset, we do not expect to reproduce the exact distributions or variances observed across a large population of real-world drivers. In particular, our simulations omit surrounding vehicles other than the lead vehicle and use fixed initial conditions, including both agent's initially equal velocities and the initial distance between them.

\subsubsection{Last glance duration}\label{sec:Glance_duration}

\begin{figure}
    \centering
    \includegraphics[]{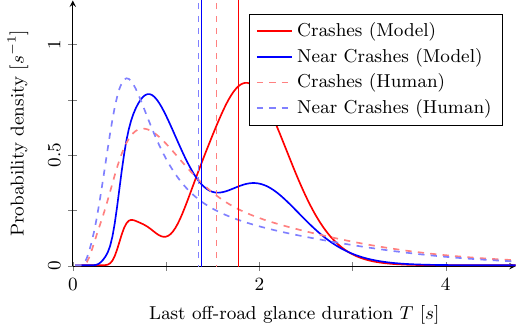}
    \caption{The distribution of last off-road glance duration differing between crashes and non-crashes, compared to human data~\cite{victor2015analysis}. The vertical lines show the respective expected values, and the densities were created using log-normal kernel density estimation.~\cite{silverman2018density}}
    \label{fig:glance_crash}
\end{figure}

In this section we analyze the impact of glance behavior on the crash outcome in aggregate to see if our model reproduces the general empirical finding that the last off-road glance prior to the crash tends to be longer for crashes than for near crashes.
Figure~\ref{fig:glance_crash} shows that observed crashes are correlated with a longer last glance duration in both simulation and human data, as expected.
For the near crashes, the simulated results correspond very well with the human data reported by Victor et al.~\cite{victor2015analysis}, with the average last off-road glance duration differing by less than $\SI{0.02}{s}$.
However, there are larger differences for crashes, with the off-road glances being significantly longer on average in the simulation. This shift can be explained by the fact that the SHRP2 data also contained crashes following shorter off-road glances resulting from other causes than the perfect mismatch phenomenon which our model is not designed to reproduce (see Section~\ref{sec:Dataset}). Furthermore, the human data exhibited markedly longer tails, regardless of the outcome. We return to this finding in the Discussion (see Section~\ref{sec:discussion}).

\subsubsection{Kinematic urgency}\label{sec:Kinematic_urgency}
\begin{figure}
    \centering
    \includegraphics[]{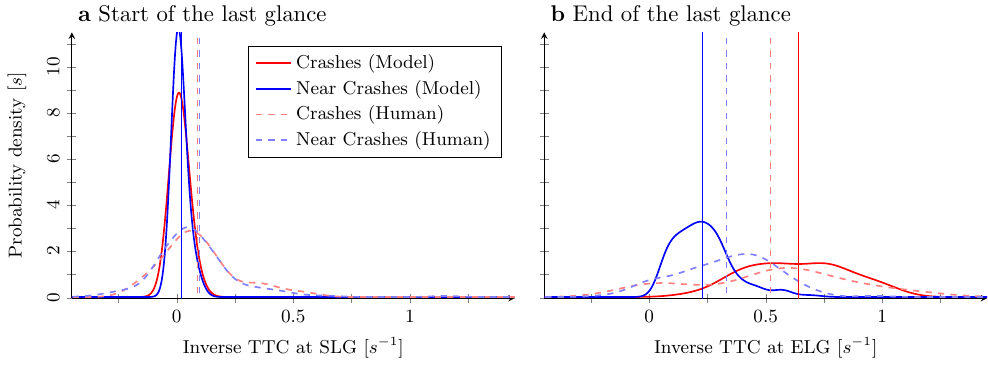}
    \caption{The distribution of urgency (based on inverse TTC), at the start and end of the last off-road glance, conditioned on the scenario outcome. The probability densities for model and human data~\cite{victor2015analysis} was generated using normal KDE~\cite{silverman2018density}, with the vertical lines indicating the expected value of each distribution.}
    \label{fig:cond_urgency}
\end{figure}

In this section, we analyze the contribution of kinematic urgency (represented as inverse TTC) to collision outcomes, investigating whether our model captures the key empirical finding that kinematic urgency is typically low (i.e., an inverse TTC close to zero) at the start of the last off-road glance (SLG) but increases strongly during the glance, and that this increase is stronger for crashes than for near crashes. 
Figure~\ref{fig:cond_urgency} shows the inverse TTC distributions at the start and end of the last off-road glance for our model and humans in crash and near crash scenarios with vertical lines annotating the mean values. 
For both the model and humans, the inverse TTC distributions at the SLG are largely equivalent for crash and near crash events, with few events with inverse TTC greater than $\SI{0.5}{s^{-1}}$ (i.e., we generally have $\text{TTC}\geq\SI{2}{s}$). This indicates that both the human and the model at this point -- having a precise (high certainty) belief about the future of the interaction -- perceived the situation as non-threatening and thus decided that it was safe to initiate an off-road glance. While the human distributions have a wider spread and higher mean values, this is, again, likely due to the higher variance in the initial kinematics condition in the human data which we limited in the simulations.
While being nearly identical at the beginning of the last off-road glance, the inverse TTC at the end of the last glance is higher for crashes (in both model and human data). This suggests that the more rapidly developing kinematic urgency during the last glance is critical in determining crash outcomes. Similar to Figure~\ref{fig:glance_crash}, the mean inverse TTC in crash cases is markedly higher than in the human data. This is again, likely, caused by the presence of different crash mechanisms in the human data which do not rely on a high inverse TTC at the end of the last off-road glance (see Section~\ref{sec:Dataset}).

\begin{figure}
    \centering
    \includegraphics[]{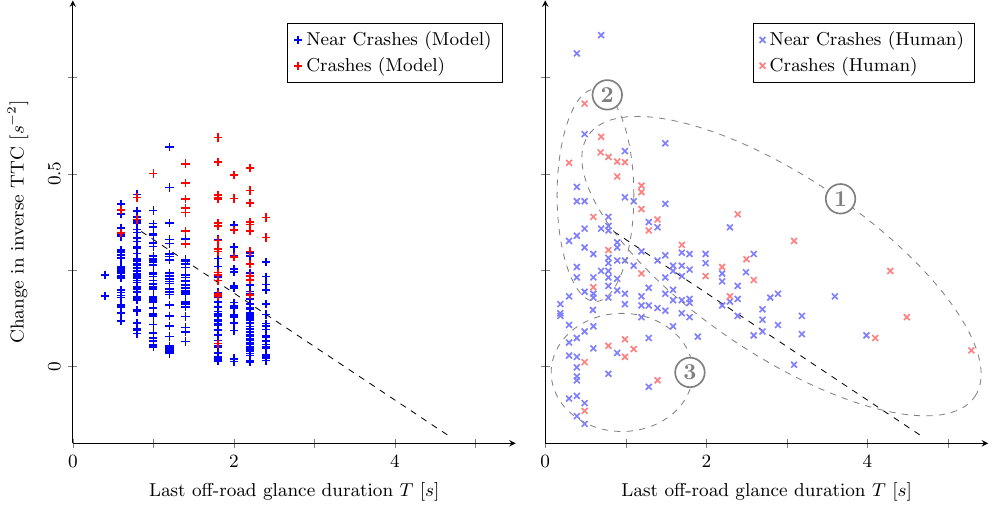}
    \caption{The distribution of last off-road glance duration $T$ and the corresponding change in urgency (based on change in inverse TTC) between different scenario outcomes. The black dashed line represent the boundary for safe glances drawn on the human data by Victor et al.~\cite{victor2015analysis}, while the ellipses described different categories of crashes. These points underlie the marginal distributions shown in Figure~\ref{fig:glance_crash}.}
    \label{fig:glance_invTTC}
\end{figure}

Next, we analyze the interaction between the change in kinematic urgency and last glance duration $T$ in producing crash outcomes, following the analysis in Victor et al.~\cite{victor2015analysis}. Consistent with Victor et al., we operationalize the change in kinematic urgency as the change rate of inverse TTC, which is computed by fitting a line to the TTC sequence in the last glance window and estimating its slope (Figure~\ref{fig:metrics}). The resulting data can be seen in Figure~\ref{fig:glance_invTTC}, where the color indicates the crash outcomes. The dashed line corresponds to the boundary of safe glances proposed by Victor et al.~\cite{victor2015analysis}. Our model captured the key effect that collisions occur more frequently above the safe crash boundary, which corresponds to the ``perfect mismatch'' case (referred to as Category 1 -- ``Inopportune Glance'' in Victor et al.~\cite{victor2015analysis}).

As mentioned in Section~\ref{sec:Dataset}, the human data also contains clusters of crashes and near crashes that Victor et al.~\cite{victor2015analysis} did not consider being caused by a ``perfect mismatch'' and which are absent from the model plot (left panel of Figure~\ref{fig:glance_invTTC}). 
Category 2 events (short off-road glances with high changes in urgency) typically reflect drivers already in an urgent situation looking for an escape route (e.g., checking the mirrors), which was unnecessary in our model as the ego agent was certain that no other vehicles were present, and did not have the option to swerve. Category 3 events (very short last glances with little change in urgency) were instead primarily caused by insufficient following distances, leaving too little time to react to braking by the lead vehicle; since our simulation used a fixed initial time gap of about $\SI{2.6}{s}$, generally considered safe for a fully attentive human~\cite{schumann2025active}, these events are likewise not reproduced.

In summary, our model successfully captures the ``perfect mismatch'' phenomena, generally reproducing the effect of glance duration and kinematic urgency on event outcomes in Category 1 crashes from Victor et al.~\cite{victor2015analysis} and Eiriksdottir et al.~\cite{eriksdottir2017perfect}.

\subsubsection{Response times}\label{sec:response_times}
\begin{figure}
    \centering
    \includegraphics[]{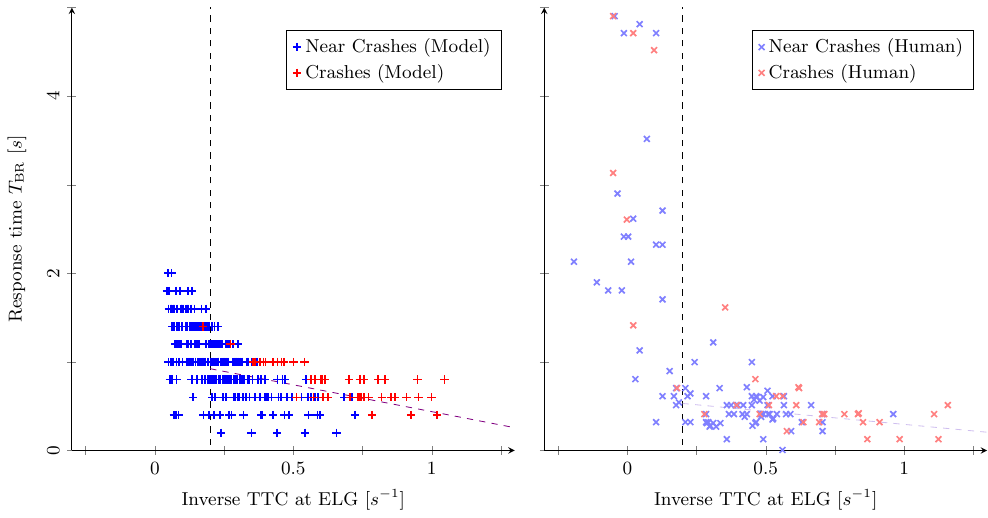}
    \caption{The brake response time $T_{\text{BR}}$ (i.e., the difference between brake onset and ELG) for both model and human data~\cite{victor2015analysis}, depending on the urgency (based on inverse TTC) at the end of the last off-road glance. The dashed vertical black line indicates the threshold for immediate human reactions suggested by Marrkula et al.~\cite{markkula2016farewell}, while the dashed horizontal lines are the result of linear regression over all the respective points to the right of that threshold (Model $R^2 = 0.216$; Human $R^2=0.061$). These points underlie the marginal distributions shown in Figure~\ref{fig:cond_urgency}\textbf{b}.}
    \label{fig:reaction_time}
\end{figure}

Finally, we show that our model reproduces the relationship between the kinematic urgency (inverse TTC) when the driver looks back to the road (i.e., at the ELG) on response time, which is an important metric for conflict avoidance models. A key finding in Markkula et al.~\cite{markkula2016farewell}, originally presented by Victor et al.~\cite{victor2015analysis} was that the inverse TTC at the ELG and the subsequent human response time exhibit a L-shaped relationship (see the right panel of Figure~\ref{fig:reaction_time}). For low urgency (inverse TTC  $< \SI{0.2}{s^{-1}}$), response times are strongly variable and similar inverse TTC values can correspond to substantially different response times ranging from $\SI{0}{s}$ to $\SI{5}{s}$. Yet, once the inverse TTC passes a threshold of approximately $\SI{0.2}{s^{-1}}$ (corresponding to $\text{TTC}=\SI{5}{s}$), response times are generally concentrated below $\SI{1}{s}$. Additionally, there is a slight negative correlation such that higher inverse TTC (stronger urgency to respond) corresponds to faster response time, a result also found by many other studies~\cite{aust2013effects,li2014effectiveness,mcdonald2019toward,bianchi2020drivers}. This signifies that the concept of response time is only meaningful in the presence of an urgent conflict, where the driver has little choice but to respond immediately. The left panel in Figure~\ref{fig:reaction_time} shows that this L-shaped relationship is generally reproduced by our model. Furthermore, the negative correlation between inverse TTC at the last glance and response times in urgent scenarios is also found for our model. 

However, for non-urgent conflicts, our model does not reproduce the longer, and highly variable, response times observed in the human data. This is a consequence of our simulation setup, where contrary to the human data in SHRP2, the lead vehicle always braked until coming to a stop, thereby necessitating a response. Furthermore, our model was unable to reproduce the observed collisions in events that were not urgent at the end of the last off-road glance, but those are Category 3 crashes (see Section~\ref{sec:Kinematic_urgency}) that we did not aim to reproduce.
Additionally, the response times produced by our model in urgent conflicts is around $\SI{0.2}{s}$ slower than human data (which contains multiple responses with $T_{\text{BR}} \leq \SI{0.1}{s}$). Possible explanations for this discrepancy are considered in the Discussion (see Section~\ref{sec:discussion}).

\section{Discussion}\label{sec:discussion}
In this work, we expanded an active inference model of human collision avoidance behavior~\cite{schumann2025active} with a visual behavior model previously implemented in a basic lane following scenario~\cite{engstrom2024resolving}. This expanded model represents visual behavior in a car following scenario and its effects on collision avoidance performance when the lead vehicle unexpectedly brakes.
Our simulations demonstrated that the model reproduces general visual time-sharing patterns, such as off-road glance duration distributions, in nominal non-conflict driving, as well as the key behavioral signatures of the perfect mismatch crash causation mechanism. In particular, we modeled a car-following scenario in which the lead vehicle braked suddenly and unexpectedly, and showed that our model could reproduce the perfect mismatch mechanism described in existing naturalistic crash and near-crash analyses~\cite{victor2015analysis,eriksdottir2017perfect}. In these studies, many front-to-rear (F2R) crashes result from a ``perfect'' temporal alignment between an off-road glance (e.g., toward a secondary task), the lead vehicle initiating braking, and the closing of the braking lead vehicle not being perceived due to occurring outside the driver's field of view during the last off-road glance. This alignment (perfect mismatch) leads to a sudden change in scenario kinematics and an increase in scenario urgency, which the visually distracted following driver is unable to respond to in time.
Specifically, previous work~\cite{victor2015analysis,eriksdottir2017perfect} showed that the key behavioral signatures distinguishing front-to-rear crashes from near crashes are: (1) longer last glances, (2) larger increases in kinematic urgency during the last glance, and (3) an interaction between glance duration and urgency change rate. Here, we demonstrate that our model is able to reproduce these empirical findings.
In addition, our model largely replicated existing results on response timing after looking back to the road~\cite{victor2015analysis, markkula2016farewell}. In particular, we reproduced the dependency of response time on scenario urgency. This finding aligns with previous work on active inference models~\cite{schumann2025active}, which demonstrate the same relationship in F2R scenarios involving a fully attentive driver who is continuously looking ahead, thus always observing the lead vehicle.

Our model offers a detailed mechanistic, and computational, account of the perfect mismatch mechanism which has so far only been described conceptually~\cite{victor2015analysis,eriksdottir2017perfect, tijerina2005eye}. First, based on continuously updated beliefs about its kinematic relation to the lead vehicle, the model generates expectations about how the situation will unfold, including both its own actions (its planned policy) and the behavior of the lead vehicle. Crucially, these beliefs and future projections are associated with varying levels of uncertainty.
In a car-following situation, when the current belief uncertainty is low and the model has a high confidence in the lead vehicle continuing at the current speed, the model infers that it safe to look away and engage in the pragmatically valuable secondary task (e.g., checking a text message on a phone).
However, while looking away, uncertainty in the belief state increases because no new observations are available for belief updating. With increased variance in the current belief about the relative position of the lead vehicle, its predicted future trajectories become more dispersed as well. This generates a need to look back to resolve uncertainty, driven by epistemic value. Thus, visual time-sharing behavior emerges from the single mandate to minimize expected free energy (i.e., maximize both pragmatic and epistemic value), similar to the original visual behavior model in~\cite{engstrom2024resolving}). 
If the situation changes drastically during the off-road glance (e.g., the lead vehicle brakes unexpectedly), the driver, which is initially unaware of this development, may not be able to respond in time, which may lead to a crash. In such cases, a key factor determining the outcome (crash or near crash) is the increase in urgency during the last off-road glance (i.e., the perfect mismatch).
Moreover, the shorter response times associated with higher urgency when the driver eventually looks back to the road are also accounted for by our model by the surprise accumulation mechanism conditioning the full policy re-planning~\cite{schumann2025active}. Specifically, collisions would be predicted to occur sooner and with higher probability in a more urgent scenario, resulting in faster surprise accumulation. Consequently, a full policy re-plan and the resulting evasive maneuver (e.g., braking) are initiated earlier.

Our model is largely based on similar principles of uncertainty management as the classical work by Senders et al.~\cite{senders1967attentional} and the more recent model by Pekkanen et al.~\cite{pekkanen2018computational}. However, these models do not explicitly model visual behavior and instead use the visual occlusion paradigm as a proxy for visual sampling. Moreover, these models focus specifically on visual sampling and lack integration into a general modeling framework. Furthermore, unlike our model, these approaches do not offer an explicit account of the exploration–exploitation trade-off (i.e., balancing epistemic and pragmatic value).

Our model is generally consistent with the suggestion by Hayhoe and colleagues~\cite{sprague2003eye,hayhoe2005eye,hayhoe2017vision}, reviewed in Marigold et al.~\cite{marigold2026and}, that a key role of gaze behavior in goal-directed motor action is to ensure task relevant reductions in uncertainty. The model is also based on similar underlying principles as Johnson et al.~\cite{johnson2014predicting}, who—building on earlier work in non-traffic contexts by Sprague and Ballard~\cite{sprague2003eye} explicitly modeled visual time-sharing behavior based on principles of uncertainty management. However, this model only addressed nominal driving scenarios (i.e., car following). Moreover, the effect of visual time-sharing on vehicle control (e.g., slowing down to manage task demands) was not explicitly addressed, whereas this is a key feature in our current model and demonstrated for our previous visual time-sharing model (Engström et al.~\cite{engstrom2024resolving}).
While Engström et al. already demonstrated that glance behavior can be modeled with active inference, the present work provides two key extensions: (i) accounting for how beliefs about surrounding vehicles (here the lead vehicle) affect visual behavior and (ii) a revised treatment of observation modeling. Specifically, Engström et al.~\cite{engstrom2024resolving} model off-road glances as non-observations: when the agent looks away from the road, it effectively receives no visual information about the surrounding state. This is implemented mathematically by treating an off-road glance as equivalent to observing a fixed reference (in this case a "null observation") independent from the current belief, resulting in zero epistemic value. While functional, this arbitrary reference does not have an obvious interpretation in terms of human visual perception or decision-making. In contrast, our formulation represents an off-road glance as an observation with a very high -- effectively uninformative -- level of ambiguity, rather than as a non-observation. This approach makes the formulation naturally extensible to partial observability. For example, the degree of ambiguity could vary continuously with the quality of visual sampling, allowing the model to represent partially occluded agents or degraded visibility due to adverse weather conditions such as fog.

It should also be noted that the commercially available human driver model from cogniBIT~\cite{de_oliveira_simulation-based_2023,rossert_cognitive_2024}, similar to our model, can simulate visual behavior in a closed-loop fashion. However, since the detailed mechanisms are not disclosed, it is difficult to assess precise similarities and differences relative to our approach.

While the model is generally able to reproduce human visual time-sharing behavior and the perfect mismatch crash causation mechanism, it is still subject to several simplifications and limitations that could be addressed in future work.
First, although our simulation results reproduce the general behavioral patterns observed in the human data, there are also some clear differences. For example, the model displays lower variance and fails to reproduce the long tail of last off-road glances in the human data (i.e., $T>\SI{3}{s}$, as shown in Figures~\ref{fig:glance_crash} and~\ref{fig:glance_invTTC})~\cite{victor2015analysis,eriksdottir2017perfect}. On the one hand, this may be due to the generation of the SHRP2 dataset, which specifically selects safety-critical edge cases (crashes and near-crashes). Since longer off-road glances are correlated with higher crash risk, this may bias the dataset toward longer glances, that is, an example of survival bias in the glance data. However, as our model parameters were fitted to reproduce visual time sharing in non-conflict scenarios, the model is not subject to this survival bias thus generates less long-tail events than seen in the human data.
On the other hand, this discrepancy may also be related to model design and simulation choices. For instance, as already discussed, the human data exhibit greater diversity in scenario kinematics than our simulations, where initial speed and headway are held approximately constant compared to the natural variation in the human data. In particular, the human data includes a substantial portion of low-speed events, in which uncertainty about a vehicle's state accumulates more slowly, enabling longer off-road glances~\cite{engstrom2024resolving}.

Another possible reason for the difference between the glance distribution generated by the model and that derived from the human data is that the current model does not account for peripheral vision(i.e., the accuracy of the visual field degrades gradually towards the outer periphery instead of cutting off, as currently modeled), assuming that no information from the forward roadway is available during off-road glances. Under this assumption, uncertainty can only be reduced through on-road glances. In reality, however, for low-eccentricity off-road glances, humans may still obtain partial (albeit lower-fidelity) information about the environment. This would reduce uncertainty accumulation and therefore make returning to the road less urgent. For instance, as shown by Summala et al.~\cite{summala1996maintaining}, peripheral visual information appears to be particularly effective for guiding lateral vehicle control.
Lastly, in the current implementation, we use fixed model parameters to represent the behavior of a heterogeneous driver population. While the good fit suggests that the model is a reasonable representation of the average driver, it does not capture individual outlier behavior such as very long off-road glances. Similar reductions in variability of response times compared to human drivers in collision-avoidance scenarios have been observed in our previous work~\cite{schumann2025active}. Future work should therefore evaluate the model under a wider range of kinematic conditions and incorporate individual differences within the driver population.

Second, another observed difference between human and model behavior is in the response time data (measured from the end of the last off-road glance). While the overall patterns in the response time data are similar, the human data contain a substantial proportion of very fast response times (i.e., $T_{\text{BR}}\leq\SI{0.3}{s}$), which are not reproduced by the model (Figure~\ref{fig:reaction_time}).
On the one hand, this discrepancy is likely attributable to the model’s current lack of peripheral vision. In particular, this precludes the bottom-up (data-driven) attentional capture by looming cues in the peripheral field~\cite{franconeri2003moving}, which could alert a human driver to the potential hazard, triggering the glance back to the road. In such situations, the evasive response is likely already being prepared before the end of the last glance (i.e., when the response-time “clock” is started), leading to very short measured response times. This further supports the incorporation of peripheral vision in the model as an important direction for future work. One possible approach is to exploit our model’s previously discussed ability to represent intermediate states of observability and model peripheral vision accordingly (e.g., assuming $r=0.1$). This would allow the agent to partially observe braking of a lead vehicle while technically looking away, allowing an early evidence accumulation towards a re-plan and, therefore, a faster reaction.
Additionally, fast reaction times in the human data may also arise when the last glance is not dedicated to a secondary task but instead serves as an active search for an escape opportunity (as discussed for Category 2 crashes in Victor et al.~\cite{victor2015analysis}). In such cases, the driver is already aware of the urgency before the end of the last off-road glance (i.e., before the official onset of the response window), which leads to faster recorded reaction times. However, since our model is not designed to capture such goal-directed escape scanning behavior, it fails to reproduce this pattern.

Third, the current model cannot account for the dynamics of information extraction and perceptual inference during on-road glances. As a result, the model typically requires only a single time frame ($\SI{0.2}{s}$) to resolve nearly all uncertainty in its beliefs about the current environmental state, which is generally shorter than observed for human drivers~\cite{morando2018reference}.
One reason for this is the model’s simplified implementation of human perception, which assumes that all objects within the field of view can be observed with equal accuracy in a single time step. In reality, however, high-acuity vision is limited to a small region of the visual field, namely the fovea~\cite{vater2022peripheral}. As a consequence, drivers must continuously scan the environment to detect and monitor relevant objects such as surrounding vehicles or lane markers. This visual search process takes time and is not currently represented in the model.
Another possible reason for the model’s comparatively short on-road glances is the assumption that state derivatives, such as velocity, are directly observable while, in reality, they need to be inferred from perceptually available information which may require multiple consecutive observations to sufficiently reduce uncertainty, potentially resulting in longer on-road glances that more closely resemble human driving behavior.
In this regard, it is likely that a more detailed representation of the driving environment would be necessary to accurately capture the duration of on-road glances. Overall, modeling the temporal dynamics of information extraction and perceptual inference during on-road glances therefore represents an important direction for future model development.

Fourth,  as already mentioned, the representation of the visual secondary task is strongly simplified in the current implementation. It abstracts away specific task features such as the location of the display relative to the forward roadway, human–machine interface design (e.g., display properties and input/output modalities), and task content (e.g., reading or sending a text message) and the social/emotional significance of the task (e.g., a perceived need to respond quickly to a received text message). Incorporating a more detailed representation of secondary tasks could potentially extend the model’s applicability to model-based human–machine interaction evaluation~\cite{burnett2011modelling}. In addition, we made several additional simplifications to human perception modeling in the current implementation. In particular, the model represents glance behavior as a simple binary state (on-road vs. off-road), whereas in reality drivers exhibit a richer set of glance actions, including driving-related glances such as mirror checks or head turns to the side, each associated with a distinct field of view (even when abstracting away fine-grained eye movements). While this limitation is not critical in the current scenario with a single lead vehicle, more complex environments involving multiple surrounding vehicles require a more comprehensive representation of glance actions.

Finally, while we showed that the current model is capable of modeling visual time sharing and its contribution to rear-end collision risk, extending it to more goal-directed, top-down gaze behavior~\cite{land1997knowledge,land2001ways,hayhoe2005eye,hayhoe2017vision} involves  several key challenges. First, the current re-planning of gaze at every timestep makes gaze selection inherently reactive. This design decision was here motivated primarily by the model’s use of an unsophisticated inference scheme~\cite{friston2021sophisticated}, which prevents the agent from anticipating how a planned glance will affect uncertainty at subsequent timesteps. The agent is therefore unable to assign a proper value to information acquired now based on its expected consequences for future beliefs. Thus, the current model cannot proactively plan sequences of glances over longer horizons in anticipation of a future kinematic actions. Second, epistemic value is currently defined solely in terms of uncertainty over low-level kinematic states, without considering whether resolving that uncertainty is relevant to the agent’s current goals.
One example of such proactive glance behavior that our current model is unable to reproduce would be the human tendency to increase the frequency of glances toward the adjacent lane when preparing for a lane change~\cite{martin2018dynamics}. Making such preemptive glances valuable would require a sophisticated inference scheme~\cite{friston2021sophisticated}, allowing the agent to anticipate that an earlier glance can reduce future uncertainty and facilitate subsequent actions, such as a lane change. Moreover, to make such glances valuable specifically when a lane change is being considered, epistemic value would need to be defined over an appropriate task-relevant outcome space, making uncertainty about the occupancy of the adjacent lane more important when a lane change is contemplated. Developing these capabilities is an important direction for future work toward a comprehensive active-inference account of human visual behavior.

To conclude, based on earlier work, we introduced an active inference-based model of visual time sharing in driving. We showed that this model provides a detailed mechanistic account of the perfect mismatch crash causation mechanism that has been empirically observed in naturalistic human driving data~\cite{victor2015analysis,eriksdottir2017perfect}. By extending our existing active inference model~\cite{engstrom2024resolving, schumann2025active, schumann2026resolving}, we provide further evidence for the feasibility of a general human driving modeling framework based on active inference. While the current model implementation is subject to several simplifications and limitations, especially regarding the modeling of driving-related glances and the representation of the secondary task, most of these can be addressed in future work.

\bibliographystyle{unsrt}
\bibliography{references}

\newpage
\appendix
\section{An active inference model of human driving}\label{app:original_model}
In this appendix, we will give a detailed description of the mechanisms underlying the active inference  model of human driving~\cite{engstrom2024resolving,schumann2025active,schumann2026resolving}.
In mathematical terms, the environment the agent acts in (which behaves in accordance with the \emph{generative process}) is described by the state $\bm{\eta}$, with the \emph{generative process}'s observation probability $\widehat{p}(\bm{o}\mid \bm{\eta})$ allowing the extraction of observable states $\bm{o}$. These observations can be used by the agent to update its belief $q(\bm{s})$ about the state $\bm{s}$ of it's internal \emph{generative model}, using that model's observation probability $p(\bm{o}\mid \bm{s})$. When selecting its own action $\bm{a}$, the agent uses the state transition function $p(\bm{s}'\mid \bm{s}, \bm{a})$ to assess the influence of those actions onto the world state and to propagate its belief forward in time.
The selected actions $\bm{a}$ will then influence the actual world state according to the \emph{generative process}'s state transition function $\widehat{p}(\bm{\eta}'\mid \bm{\eta}, \bm{a})$.
The specific driving model uses a time-wise discrete approach with a continuous state $\bm{s}$ in the generative model. To represent the agent's belief $q(\bm{s})$, we use a set of $N$ initially independent and identically distributed particles
\begin{equation}
\bm{S} = \{\bm{s}_1, \dots, \bm{s}_N\}, \qquad \bm{s}_n \sim q(\bm{s}).
\end{equation}
For brevity, we denote $\bm{S} = \bm{s}_{1:N}$.\footnote{To avoid repetition, we will occasionally use the phrase ``belief $\bm{S}$'' as shorthand for ``belief $q(\bm{s})$ represented by the set of i.i.d.\ samples $\bm{S}$''.} While this means that the resulting representation can be somewhat noisy, it has the advantage of losing less of the expressiveness of a non-linear \emph{generative model} than, say, normal distributions, and also allow simpler implementations~\cite{doucet2001introduction}. Given the time-wise discrete implementation, we can simulate an agent's behavior over consecutive time-steps by repeating the following steps. 
\begin{enumerate}
    \item At timestep $t$, and agent first has to update its previous belief $\bm{S}_{t-1}$ using the previous action $\bm{a}_{t-1}$ and the \emph{generative model}'s state transition function to form the expected belief $\bm{S}_{A,t}$ (where the subscript $A$ denotes that this is the expected belief conditioned on the previous action), with
    \begin{equation}
        \bm{s}_{A,t,1:N} \sim p(\bm{s}_{A,t} \vert  \bm{s}_{t-1,1:N}, \bm{a}_{t-1})\footnote{
        This formulation is used here and later as the shorthand for the independent sampling $\bm{S}_{A,t} = \{\bm{s}_{A,t,i} \sim p(\bm{s}_{A,t} \vert  \bm{s}_{t-1,n}, \bm{a}_{t-1}) \mid \bm{s}_{t-1,n} \in \bm{S}_{t-1} \}$.
        } \,.
    \end{equation}
    This expected belief then serves as the prior in the Bayesian inference -- given an observation $\bm{o}_t$ -- to find the new belief $\bm{S}_t$ as the posterior, where the likelihood is the \emph{generative model's} observation probability $p(\bm{o}_t \mid \bm{s}_t)$. A detailed mathematical description of this update is given in Schumann~et al.~\cite{schumann2025active}, but in principle -- under the assumption of a Gaussian likelihood -- one can use a Gaussian kernel density estimation on $\bm{S}_{A,t}$ to represent it as a \emph{gaussian mixture model (GMM)}, making it a conjugate prior. Consequently, the posterior will be a GMM as well, from which sampling the new set of i.i.d. samples $\bm{S}_t$ is trivial.
    \item The agent considers different policies (i.e., sequences of $H$ actions) $\bm{\pi}_t = \bm{a}_{t:t+H-1}$ to select. Given such a policy, it will project the beliefs $\widetilde{\bm{S}}_{\tau}$ (for the time-steps $\tau \in \{t+1, \hdots, t+H\}$ within the prediction horizon), with
    \begin{equation}
        \widetilde{\bm{s}}_{\tau,1:N} \sim p(\bm{s}_{\tau} \vert  \widetilde{\bm{s}}_{\tau-1,1:N}, \bm{a}_{\tau-1}) \footnote{For readability, we will implicitly assume the dependence of the predicted belief on a given policy (i.e., $\widetilde{\bm{S}}_{\tau} = \widetilde{\bm{S}}_{\tau}(\bm{\pi}_t)$)}
    \end{equation}
    and $\widetilde{\bm{S}}_{t} = \bm{S}_t$. Importantly, we assume here that we can factorize the state transition function between the states associated with the modeled ego agent $\bm{s}^{\text{ego}}$ (dependent on $\bm{\pi}_t$) and the states $\bm{s}^{V}$ associated with the surrounding agents $\nu \in V$, which are therefore independent of $\bm{\pi}$. Consequently, we only need to predict the states of those surrounding agents only once at each timestep. \\
    An important aspect of the original collision avoidance model is the use of norm-conditioned behavior predictions. Specifically, the state transition function can be split into the kinematic likelihood $p_0$ as well as the \emph{projected normative probability}\footnote{We here assume that the implemented norms are non-interactive (\emph{i.e.}, $\breve{p}_{n}$ only depends on the surrounding agents themselves). The impact of interactive norms is discussed in Schumann et al.~\cite{schumann2026resolving}.} $\breve{p}_{n}$ -- based on the \emph{normative probability} $p_n$ -- with
    \begin{equation}\label{eq:state_transition_function}
        p(\bm{s}' \vert \bm{s}, \bm{a}) \propto p_0\left({\bm{s}^{\text{ego}}}' \vert \bm{s}^{\text{ego}}, \bm{a}\right)p_0\left({\bm{s}^{V}}' \vert \bm{s}^{V}\right)\breve{p}_{n}\left({\bm{s}^{V}}'\right) \,,
    \end{equation}
    where
    \begin{equation}\label{eq:norm_implement}
        \breve{p}_n(\bm{s}_\tau^V) \propto \min \left\{ p_{n}(\bm{s}_\tau^V), 2\frac{p_{n}(\breve{\bm{s}}_{\tau+1}^V)\,p_{n}(\breve{\bm{s}}_{\tau+H_{n}}^V)}{p_{n}(\breve{\bm{s}}_{\tau+1}^V) + p_{n}(\breve{\bm{s}}_{\tau+H_{n}}^V)}   \right\}\, ,
    \end{equation}
    with
    \begin{equation}
        \breve{\bm{s}}_{\tau+1}^V = \mathbb{E}_{p_0\left({\bm{s}^{V}} \vert \bm{s}_{\tau}^{V}\right)} \bm{s}^{V} \,.
    \end{equation}
    This normative bias represents the expectation by human drivers that other road users will behave predictably in traffic according to established customs~\cite{laurent_traffic_2021, abbas_drivers_2024}, such as following their own lane, even if other options are kinematically feasible. To capture the delayed effect of control inputs such as acceleration or steering rate -- whose influence on state unfolds only gradually through the vehicle dynamics -- the norm is evaluated not only at the immediate next step (i.e., evaluating $p_{n}(\breve{\bm{s}}_{\tau+1}^V)$) but also at a short auxiliary horizon $H_n$, which is distinct from the planning horizon and chosen such that dynamically induced norm violations can manifest. The projected normative probability in Equation~\eqref{eq:norm_implement} combines these evaluations using a harmonic mean, which acts as a smooth approximation of a minimum while still retaining sensitivity to less critical states (i.e., if two control inputs lead to norm violations after $H_n$ steps, there is some preference for the one which does not immediately produce a violation). The outer minimum ensures that if the current or imminent state is already strongly norm-violating, the model does not artificially maintain a belief in norm compliance. In such cases, the prediction reverts to relying purely on the kinematic likelihood~\cite{schumann2025active}.
    
    \item Candidate policies are evaluated based on the EFE, which we define~\cite{schumann2025active,friston_active_2017} as
    \begin{equation}\label{eq:EFE}
        G(\bm{\pi}_t) = -\sum\limits_{\tau} \underbrace{\mathbb{E}_{\widetilde{q}(\bm{s}_\tau)}\mathbb{E}_{p(\bm{o}_{\tau}\mid\bm{s}_\tau)} \ln(p(\bm{o}_{\tau}))}_{\text{Pragmatic value} \, g_{\text{prag}}} + \underbrace{ \overbrace{\mathcal{H}(\mathbb{E}_{\widetilde{q}(\bm{s}_{\tau})} p(\bm{o}_{\tau}\mid \bm{s}_{\tau}))}^{\text{Posterior predictive entropy}}  - \overbrace{\mathbb{E}_{\widetilde{q}(\bm{s}_{\tau})} \mathcal{H}(p(\bm{o}_{\tau}\mid \bm{s}_{\tau}))}^{\text{Expected Ambiguity}}}_{\text{Epistemic value}\, g_{\text{epist}}} 
    \end{equation}
    Here, $p(\bm{o})$ is the preference prior of the agent. In our particle-based approximation, this is then defined as
    \begin{equation}\label{eq:EFE_implemented}
        \begin{aligned}
            G(\bm{\pi}_t) \approx -\sum\limits_{\tau}& \underbrace{\frac{1}{N}\sum\limits_n  \ln(p(\widetilde{\bm{o}}_{\tau,n}))}_{\text{Pragmatic value}\, g_{\text{prag}}} \\
            & + \underbrace{ \overbrace{\frac{1}{N}\sum\limits_m  -\ln\left(\frac{1}{N}\sum\limits_n \int p(\widetilde{\bm{o}}_{\tau,m}\mid \bm{s}_{\tau})\widetilde{q}_n(\bm{s}_{\tau})\mathrm{d}\bm{s}_{\tau} \right)}^{\text{Posterior predictive entropy}}  - \overbrace{\frac{1}{N}\sum\limits_n \mathcal{H}(p(\bm{o}_{\tau}\mid \widetilde{\bm{s}}_{\tau,n}))}^{\text{Expected Ambiguity}}}_{\text{Epistemic value}\, g_{\text{epist}}} 
        \end{aligned}
    \end{equation}
    where $\widetilde{\bm{o}}_{\tau,1:N} \sim p(\bm{o}_{\tau}\mid \widetilde{\bm{s}}_{\tau,1:N})$ is the particle representation of $\widetilde{q}(\bm{o}) = \mathbb{E}_{\widetilde{q}(\bm{s}_{\tau})} p(\bm{o}_{\tau}\mid \bm{s}_{\tau})$. Given our assumption of a Gaussian observation probability, $\mathcal{H}(p(\bm{o}_{\tau}\mid \widetilde{\bm{s}}_{\tau,n}))$ can be calculated analytically. For the PPE, we apply Gaussian kernel density estimation to the particles $\widetilde{\bm{S}}_{\tau}$, with $\widetilde{q}_n(\bm{s}_{\tau})$ being the kernel centered on $\widetilde{\bm{s}}_{\tau,n}$. Consequently, the integral over $\bm{s}_{\tau}$ can be computed analytically as well. 
    \item To minimize $G(\bm{\pi})$ and find the chosen policy $\bm{\pi}^*_t$, we use the cross entropy method~\cite{schumann2025active}. Importantly, for the kinematic actions, we only optimize the full policy (also referred to as \emph{re-planning}~\cite{schumann2025active,schumann2026resolving}) if the accumulated surprise $E_t$ of the agent reaches the threshold of $1$. Specifically, the accumulated surprise is based on the pragmatic value, with less preferred observations leading to a faster evidence accumulation:
    \begin{equation}
        E_t = E_{t-1} + \lambda \left(H \underset{\bm{o}}{\max} \ln (p(\bm{o})) - \sum\limits_{\tau} \frac{1}{N}\sum\limits_n  \ln(p(\widetilde{\bm{o}}_{\tau,n}))   \right)
    \end{equation}
    If this threshold is not reached, we maintain all but the already executed action from the previous policy $\bm{\pi}^*_{t-1}$. We then extend the policy by one step by optimizing the last action $\bm{a}_{t+H-1}$.
    \item The first action $\bm{a}^*_t \in \bm{\pi}^*_{t}$ is passed to the \emph{generative process} to update the environment. 
\end{enumerate}

In regard to the implementation details of the \emph{generative model} and preference prior, we mostly reuse the presented original model~\cite{schumann2025active}. This for example refers to the angle-based perception or the bicycle model-based state transition function.

\subsection{Additional norms}\label{sec:new_norms}
One notable change in the model compared to original model~\cite{schumann2025active} can be found in the implementation of the normative likelihood $p_n$. Specifically, while the original model was limited to norms of lane following and respecting traffic lights, we here introduce a \emph{speed keeping norm} and a \emph{reasonable braking norm} to facilitate the model's reasoning about potential front-to-rear conflicts induced by other vehicles. Motivated by the fact that in normal traffic, hard braking at above $\SI{5}{ms^{-2}}$ deceleration is very uncommon and road user speed is typically bounded by a small deviation $\Delta v$ from the speed limit (i.e., to not over speed or disrupt traffic flow~\cite{yuan2022developing, jiang2018experimental}\footnote{For instance, California Vehicle Code $\S 22400$ states that ``No person shall drive upon a highway at such a slow speed as to impede or block the normal and reasonable movement of traffic unless the reduced speed is necessary for safe operation, because of a grade, or in compliance with law.''~\cite{Vehicle_Code}}), we implement the following normative probability function
\begin{equation}\label{eq:speed_tolerance}
    \prod_{\nu \in V} \begin{cases}
        1 & \vert v_{\nu} - v_0 \vert \leq \Delta v  \;\land\; \vert a_{\nu}\vert \leq \SI{5}{m.s^{-2}}  \\
        0.001 & \vert v_{\nu} - v_0 \vert > \Delta v \;\lor\; \vert a_{\nu}\vert > \SI{5}{m.s^{-2}} 
    \end{cases} \,,
\end{equation}
where $v_0$ is the speed limit. We multiply this term to the \emph{normative probability}~\cite{schumann2025active} $p_n$ from Equation~\eqref{eq:norm_implement}. Here, multiplication ensures that violation of these speed expectations only result in the model losing trust (i.e., having more uncertain beliefs) that the surrounding agent will follow the normative speed expectations, while retaining its belief in other norms such as lane following.

\section{Adding glance behavior}\label{app:glance_behavior}
In this work, we extend the original collision avoidance model~\cite{schumann2025active} described above by extending the action space from the kinematic control actions of the bicycle model (i.e., acceleration $a$ and steering rate $\omega$) to include a glance action $r$ (i.e., we now have $\bm{a}_r = \bm{a} \cup \{r\}$). If $r=1$, the agent will look at the road (on-road glance) and be able to make observations, while for $r=0$, the agent will focus on a secondary task (off-road glance). By also extending the state $\bm{s}$ to $\bm{s}_r = \bm{s} \cup \{r_s, \mathcal{C}_s\}$ ($\mathcal{C}_s$ will be defined later) with the state transition function
\begin{equation}\label{eq:new_state_transition}
    p(\bm{s}_r' \mid \bm{s}_r, \bm{a}_r) = \delta (r_s' - r) \, p(\bm{s}' \mid \bm{s}, \bm{a}) p(\mathcal{C}_s'\vert \bm{s}_r, \bm{a})  \, ,
\end{equation}
we can carry this action to the observation probability, where we assume that off-road glance means that the surrounding agents $V$ can no longer be observed\footnote{As the influence of off-road glances on the observability of the ego agent has been explored before~\cite{engstrom2024resolving}, we will disregard it here for simplicities sake.}. Specifically, in our assumed normally distributed observation probability with the diagonal matrix $\bm{\Sigma}_{o}^V$, we set the variance associated with the states of the surrounding vehicles $V$ to approach infinity:
\begin{equation}\label{eq:new_obs_probability}
    p(\bm{o} \mid \bm{s}_r) = \mathcal{N}\left(\bm{o}^{\text{ego}} \mid \bm{s}^{\text{ego}}, 
        \bm{\Sigma}_{o,\text{ego}}\right) \,\,\mathcal{N}\left(\bm{o}^V \mid \bm{s}^V, \begin{cases}
        \underset{\alpha\rightarrow \infty}{\lim} \alpha \bm{\Sigma}_{o}^V(\bm{s}) & r_s = 0 \\
        \bm{\Sigma}_{o}^V(\bm{s}) & r_s = 1 \\
    \end{cases}  \right) \,.
\end{equation}
Specifically, this has the effect that for an off-glance, there is no mutual information between the state $\bm{s}^V$ and $\bm{o}^V$. This means, for instance, that during the belief update described above the agent needs to use its expected belief for the surrounding agents (i.e., $\bm{S}_t^V \approx \bm{S}^V_{A,t}$). 
Here, it must be noted that this implementation implies that a single observation step can reduce uncertainty as far as possible. While this is convenient for modeling purposes, we must acknowledge that this is a significant simplification of human perception. In reality, human perception is limited both by the narrow focus area of the eye, as well as mechanical constraints on eye movement (saccade length is usually tens of milliseconds, and focusing takes further time~\cite{vater2022peripheral}). 

However, this change to the observation probability requires further adjustments to the original collision avoidance model~\cite{schumann2025active}. Specifically, the preference distribution from Equation~\eqref{eq:EFE} is originally defined to factorize as 
\begin{equation}
    p(\bm{o}) = p_{\text{coll}}(\bm{o})\, p_{\text{rest}}(\bm{o}^{\text{ego}})\,,
\end{equation}

where the preference over collision outcomes $p_{\text{coll}} = p_{\text{coll},\mathcal{C}}(\mathcal{C}(\bm{o}))$ depends on both ego and other agent observations, with $\mathcal{C}$ being a classifier regarding the existing of a collision and $p_{\text{coll},\mathcal{C}}$ being the preference prior conditioned on the existence of a collision. Meanwhile, the preference over other outcome modalities $p_{\text{rest}}$ (such as velocity preferences or lane keeping) only depends on ego observations. Under an off-road glance ($r_s=0$), the observations $\widetilde{\bm{o}}^V$ become effectively uniformly random across an infinite space, which would make it extremely unlikely to predict any crashes, even if they are very likely in the predicted belief $\widetilde{\bm{S}}_\tau$. This is problematic, as it unrealistic for an agent to ignore kinematically likely crashes simply because it is not currently looking. To address this, we us the previously introduced state variable $\mathcal{C}_s$ which represents the predicted collision preference given the current state, action, and the state transition distribution
\begin{equation}
    p(\mathcal{C}_s' \mid \bm{s}_r, \bm{a}) = \mathbb{E}_{p(\bm{s}' \mid \bm{s}, \bm{a})} \, \delta\left(\mathcal{C}_s' - \mathcal{C}(\bm{s}')\right) \,.
\end{equation}
We assume a deterministic observation for this component:
\begin{equation}
    p(\mathcal{C}_o \mid \bm{s}_r) = \delta(\mathcal{C}_o - \mathcal{C}_s) \,.
\end{equation}
We then define the adjusted preference prior over the augmented observation $\bm{o}_r$ , where we also assume (with $p(r_o \mid r_s) = \delta(r_o - r_s) $) that the glance state is kinematically valuable (where the $g_r<0$ is the pragmatic cost associated with on-road glances, which for example represents the human desire to concentrate on a secondary task): 
\begin{equation}\label{eq:new_preference_prior}
    p(\bm{o}_r) \propto p_{\text{coll},\mathcal{C}}(\mathcal{C}_o) \, p_{\text{rest}}(\bm{o}^{\text{ego}}) \begin{cases}
        1 & r_o = 0 \\
        \exp (g_r) & r_o = 1 \\
    \end{cases}  \,.
\end{equation}
This modification ensures that the agent continues to respond to previously observed collision risks, even when performing off-road glances. Specifically, the collision preference still forms a tradeoff with the secondary task preference so that the agent cannot permanently attend to the secondary task (off-road glances) to avoid responding to predicted collisions.

Given that $r$ is a binary, non-kinematic action, we do not apply cross-entropy method–based optimization or re-planning based on accumulated surprise. Instead, we assume that the corresponding policy is updated at every timestep.
On the one hand, this design choice is motivated by the fact that a glance has an immediate, local effect only on the current predicted timestep and does not influence future state transitions (Equation~\eqref{eq:new_state_transition}). Consequently, glance decisions across time can be optimized independently, reducing the combinatorial space from $2^H$ possible glance policies to $2H$ relevant candidates (where $2H - 2$ choices are effectively irrelevant, since the belong to parts of the policy that is never executed).
On the other hand, this stepwise optimization avoids a pathological behavior that would arise under evidence accumulation-based re-planning. In such a setting, uncertainty accumulates monotonically over the prediction horizon, since predicted observations do not affect subsequent predicted states in our unsophisticated inference scheme~\cite{friston2021sophisticated}. As a result, a sequence-level optimization may defer all glancing actions until uncertainty approaches a critical threshold and then switch to glancing at every subsequent timestep. Updating the policy at each timestep prevents this “late-onset continuous looking” behavior and ensures that glance decisions remain responsive to the current belief state rather than being driven solely by accumulated future uncertainty.

\section{Deriving glance behavior}
In the appendix, we provide detailed derivations of our predictions of the glance behavior produced by our model.

\subsection{Calculating the epistemic advantage of off-road glances}\label{App:Epistemic_value}
The part of the epistemic value $g_{\text{epist},r}$ that depends on the glance state $r$ is the one of the surrounding vehicles. Based on the assumption of a normally distributed predicted belief $\widetilde{q}(\bm{s}^V_{\tau})$ and a normally distributed observation probability (Equation~\eqref{eq:new_obs_probability}), we can use Equation~\eqref{eq:EFE} to derive that 
\begin{equation}
    \begin{aligned}
        g_{\text{epist},r} & = \mathcal{H}(\mathbb{E}_{\widetilde{q}(\bm{s}_{r,\tau})} p(\bm{o}_{\tau}^V\mid \bm{s}_{r,\tau})) - \mathbb{E}_{\widetilde{q}(\bm{s}_{r,\tau})} \mathcal{H}(p(\bm{o}_{\tau}^V\mid \bm{s}_{r,\tau}))  \\
        & \approx \mathcal{H}\left(\mathbb{E}_{\mathcal{N}(\bm{s}_{\tau}^V \mid \bm{\mu}_{\tau}^V, \bm{\Sigma}_{\tau}^V)} \mathcal{N}\left(\bm{o}^V \mid \bm{s}^V, \begin{cases}
        \underset{\alpha\rightarrow \infty}{\lim} \alpha \bm{\Sigma}_{o}^V(\bm{s}) & r_s = 0 \\
        \bm{\Sigma}_{o}^V & r_s = 1 \\
    \end{cases}  \right)\right) \\
    & \hphantom{=} \,\, - \mathbb{E}_{\mathcal{N}(\bm{s}_{\tau}^V \mid \bm{\mu}_{\tau}^V, \bm{\Sigma}_{\tau}^V)} \mathcal{H}\left(\mathcal{N}\left(\bm{o}^V \mid \bm{s}^V, \begin{cases}
        \underset{\alpha\rightarrow \infty}{\lim} \alpha \bm{\Sigma}_{o}^V(\bm{s}) & r_s = 0 \\
        \bm{\Sigma}_{o}^V & r_s = 1 \\
    \end{cases}  \right)\right) \\
        & \approx \mathcal{H}\left( \mathcal{N}\left(\bm{o}^V \mid \bm{\mu}_{\tau}^V, \bm{\Sigma}_{\tau}^V + \begin{cases}
        \underset{\alpha\rightarrow \infty}{\lim} \alpha \bm{\Sigma}_{o}^V(\bm{s}) & r_s = 0 \\
        \bm{\Sigma}_{o}^V & r_s = 1 \\
    \end{cases}  \right)\right)   \\
    & \hphantom{=} \,\, - c - \mathbb{E}_{\mathcal{N}(\bm{s}_{\tau}^V \mid \bm{\mu}_{\tau}^V, \bm{\Sigma}_{\tau}^V)} \frac{1}{2}\ln \left\vert \begin{cases}
        \underset{\alpha\rightarrow \infty}{\lim} \alpha \bm{\Sigma}_{o}^V(\bm{s}) & r_s = 0 \\
        \bm{\Sigma}_{o}^V & r_s = 1 \\
    \end{cases}  \right\vert\\
        & \approx c + \frac{1}{2}\ln\left\vert \bm{\Sigma}_{\tau}^V + \begin{cases}
        \underset{\alpha\rightarrow \infty}{\lim} \alpha \bm{\Sigma}_{o}^V(\bm{s}) & r_s = 0 \\
        \bm{\Sigma}_{o}^V & r_s = 1 \\
    \end{cases} \right\vert  - c - \frac{1}{2}\ln \left\vert \begin{cases}
        \underset{\alpha\rightarrow \infty}{\lim} \alpha \bm{\Sigma}_{o}^V(\bm{s}) & r_s = 0 \\
        \bm{\Sigma}_{o}^V & r_s = 1 \\
    \end{cases}  \right\vert\\
        & \approx \frac{1}{2}
        \begin{cases}
        \underset{\alpha \rightarrow \infty}{\lim} \ln\vert \bm{\Sigma}_{\tau}^V + \alpha \bm{\Sigma}_{o}^V(\bm{s}) \vert  - \ln\vert \alpha \bm{\Sigma}_{o}^V(\bm{s}) \vert  & r = 0 \\
          \ln\vert \bm{\Sigma}_{\tau}^V + \bm{\Sigma}_{o}^V \vert  - \ln\vert \bm{\Sigma}_{o}^V \vert    & r = 1 \\
        \end{cases}
    \end{aligned}
\end{equation}

Here, it can be easily seen that for the off-glance with $r=0$, the corresponding epistemic value will be
\begin{equation}
\begin{aligned}
    g_{\text{epist},r=0} &= \frac{1}{2}\underset{\alpha \rightarrow \infty}{\lim}\left( \ln\vert \bm{\Sigma}_{\tau}^V + \alpha \bm{\Sigma}_{o}^V(\bm{s}) \vert  - \ln\vert \alpha \bm{\Sigma}_{o}^V(\bm{s}) \vert \right)\\
    & = \frac{1}{2}\underset{\alpha \rightarrow \infty}{\lim}\left( \ln\left\vert \alpha \bm{\Sigma}_{o}^V(\bm{s}) \left( \frac{1}{\alpha} {\bm{\Sigma}_{o}^V}^{-1}(\bm{s})\bm{\Sigma}_{\tau}^V + \bm{I}\right) \right\vert  - \ln\vert \alpha \bm{\Sigma}_{o}^V(\bm{s}) \vert \right)\\
    & = \frac{1}{2}\underset{\alpha \rightarrow \infty}{\lim}\left( \ln\left(\left\vert \alpha \bm{\Sigma}_{o}^V(\bm{s})\right\vert \left\vert \frac{1}{\alpha} {\bm{\Sigma}_{o}^V}^{-1}(\bm{s})\bm{\Sigma}_{\tau}^V + \bm{I} \right\vert\right)  - \ln\vert \alpha \bm{\Sigma}_{o}^V(\bm{s}) \vert \right)\\
    & = \frac{1}{2}\underset{\alpha \rightarrow \infty}{\lim}\left( \ln\left\vert \alpha \bm{\Sigma}_{o}^V(\bm{s})\right\vert + \ln \left\vert \frac{1}{\alpha} {\bm{\Sigma}_{o}^V}^{-1}(\bm{s})\bm{\Sigma}_{\tau}^V + \bm{I} \right\vert - \ln\vert \alpha \bm{\Sigma}_{o}^V(\bm{s}) \vert \right)\\
    & = \frac{1}{2}\underset{\alpha \rightarrow \infty}{\lim} \ln \left\vert \frac{1}{\alpha} {\bm{\Sigma}_{o}^V}^{-1}(\bm{s})\bm{\Sigma}_{\tau}^V + \bm{I} \right\vert \\
    & = \frac{1}{2}\ln \left\vert \bm{I} \right\vert \\
    & = 0 \,.
\end{aligned}
\end{equation}
The idea that the non-information seeking action will not have an epistemic value is consistent with previous work~\cite{engstrom2024resolving,schumann2026resolving}. Meanwhile, for $r=1$, assuming that as full rank covariance matrices $\bm{\Sigma}_{\tau}^V $ and $\bm{\Sigma}_{o}^V$ are positive definite, we can use Minkowski's determinant inequality~\cite{horn2012matrix} and Jensen's inequality to show that
\begin{equation}\label{eq:matrix_det_inequality}
    \vert \bm{\Sigma}_{\tau}^V + \bm{\Sigma}_{o}^V \vert \geq \vert\bm{\Sigma}_{\tau}^V\vert + \vert\bm{\Sigma}_{o}^V\vert
\end{equation}
and that therefore, we have
\begin{equation}\label{eq:epistemic_advantage}
    \begin{aligned}
        g_{\text{epist},r=1} & = \underbrace{\frac{1}{2}\ln\vert \bm{\Sigma}_{\tau}^V + \bm{\Sigma}_{o}^V \vert}_{PPE}  - \underbrace{\frac{1}{2}\ln\vert \bm{\Sigma}_{o}^V}_{EA} \vert \\
        & \geq \frac{1}{2}\ln \frac{ \vert\bm{\Sigma}_{\tau}^V\vert + \vert\bm{\Sigma}_{o}^V\vert}{\vert\bm{\Sigma}_{o}^V\vert} \\
        & \geq \frac{1}{2}\ln \left(\frac{ \vert\bm{\Sigma}_{\tau}^V\vert}{\vert\bm{\Sigma}_{o}^V\vert} + 1 \right)\\
    \end{aligned}
\end{equation}
As can be seen, $g_{\text{epist},r=1} > 0$ will grow monotonically with $\vert\bm{\Sigma}_{\tau}^V\vert$. It would also fall monotonically with $\vert\bm{\Sigma}_{o}^V\vert$, but as we assume $\vert\bm{\Sigma}_{o}^V\vert$ to be constant, this is not really relevant. Importantly, under this assumption, we can see that EA is indeed constant, and the epistemic value of on-road glances are driven by the PPE, which is dominated by $\bm{\Sigma}_{\tau}^V$ (i.e., the uncertainty in the belief $\widetilde{q}(\bm{s}_{r,\tau})$).

\subsection{Calculate the average off-road glance duration}\label{app:noise_calculation}
As shown above, the epistemic value of on-road glances is primarily determined by the uncertainty $\bm{\Sigma}_{\tau}^V$. Given that under unsophisticated inference road glance are selected independently at each timestep, and we only execute the first timestep in each policy due to constant re-planing, we have to determine the uncertainty $\vert \bm{\Sigma}_{t+1}^V\vert$. This inherently depends on the state transition function (Equation~\eqref{eq:state_transition_function}).
For the sake of analytical tractability, we approximate the two relevant terms thereof (the kinematic and normative likelihoods) as Gaussian distributions and linearize the dynamic model underlying the kinematic likelihood, such that
\begin{equation}\label{eq:state_transition_approx}
\begin{aligned}
    p({\bm{s}^V}' \vert \bm{s}^V, \bm{a}) & \propto p_0\left({\bm{s}^{V}}' \vert \bm{s}^{V}\right)\breve{p}_{n}\left({\bm{s}^{V}}'\right) \\
    & \propto \mathcal{N}\left({\bm{s}^{V}}'\mid \bm{A}\bm{s}^{V} + \bm{b}, \bm{\Sigma}_{s}^V   \right) \mathcal{N}\left({\bm{s}^{V}}'\mid \bm{\mu}_n, \bm{\Sigma}_{n}\right) \\
    & \propto \mathcal{N}\left({\bm{s}^{V}}' \mid \left({\bm{\Sigma}_{s}^V}^{-1} + \bm{\Sigma}_{n}^{-1} \right)^{-1} \left({\bm{\Sigma}_{s}^V}^{-1} \left( \bm{A}\bm{s}^{V} + \bm{b}\right) + \bm{\Sigma}_{n}^{-1} \bm{\mu}_n\right)  , \left({\bm{\Sigma}_{s}^V}^{-1} + \bm{\Sigma}_{n}^{-1} \right)^{-1}  \right)\\
    & \propto \mathcal{N}\left({\bm{s}^{V}}' \mid \bm{A}_{n}\bm{s}^{V} + \bm{b}_n ,\bm{\Sigma}_{s,n} \right)
\end{aligned}
\end{equation}
We now also have to determine the current uncertainty $\bm{\Sigma}_t^V$. There, assuming we know $\bm{\Sigma}_{t-1}^V \in \mathbb{R}^{d\times d}$, we obtain the variance of the expected belief using one step belief propagation, which according to standard convolution rules~\cite{horn2012matrix} is
\begin{equation}
\begin{aligned}
    \bm{\Sigma}_{A,t}^V & = \bm{\Sigma}_{t-1}^V + \bm{A}_{n}\bm{\Sigma}_{s,n}\bm{A}_{n}^T \\
    & = \bm{\Sigma}_{t-1}^V  + \underbrace{\bm{\Sigma}_{s,n} {\bm{\Sigma}_{s}^V}^{-1} \bm{A}\bm{\Sigma}_{s,n}  \bm{A}^T {\bm{\Sigma}_{s}^V}^{-1} \bm{\Sigma}_{s,n}}_{\bm{\Sigma}_{A,n}}    \,.
\end{aligned}
\end{equation}

During Bayesian updating with the likelihood (the observation probability in Equation~\eqref{eq:new_obs_probability}) centered around the belief state, the resulting variance in the posterior is then the harmonic sum~\cite{horn2012matrix} of the variances in the prior ($\bm{\Sigma}_{A,t^V}$) and likelihood, resulting in
\begin{equation}
    \bm{\Sigma}_t^V = \left({\bm{\Sigma}_{A,t}^V}^{-1} + \left(\begin{cases}
        \underset{\alpha\rightarrow \infty}{\lim} \alpha \bm{\Sigma}_{o}^V(\bm{s}) & r_s = 0 \\
        \bm{\Sigma}_{o}^V & r_s = 1 \\
    \end{cases}\right)^{-1}  \right)^{-1}
\end{equation}
We can therefore consider two cases:
\begin{itemize}
    \item $r_{s,t} = 1$: During the current belief update, we are looking at the road. In that case, we get the result of 
    \begin{equation}
        \bm{\Sigma}_t^V =\left({\bm{\Sigma}_{A,t}^V}^{-1} + {\bm{\Sigma}_{o}^V}^{-1}  \right)^{-1} \,.
    \end{equation}
    Here, assuming that our observations are generally very accurate compared to the belief (i.e., $\vert \bm{\Sigma}_{o}^V \vert \ll \vert \bm{\Sigma}_{A,t}^V\vert $), we can roughly assume that
    \begin{equation}
        \bm{\Sigma}_t^V \approx \bm{\Sigma}_{o}^V\,.
    \end{equation}
    in other words, when observing the world, we can reduce the uncertainty in our belief as far as our observation precision allows.
    \item $r_{s,t} = 0$: During the belief update, we do not look at the road. In that case, as discussed earlier, our new belief (and therefore its uncertainty) will correspond to the expected belief, with
    \begin{equation}
    \begin{aligned}
        \bm{\Sigma}_t^V &= \left({\bm{\Sigma}_{A,t}^V}^{-1} + \underset{\alpha\rightarrow \infty}{\lim} (\alpha \bm{\Sigma}_{o}^V(\bm{s}))^{-1}  \right)^{-1} \\
        &= \left({\bm{\Sigma}_{A,t}^V}^{-1} + \underset{\alpha\rightarrow \infty}{\lim} \alpha^{-1}\bm{\Sigma}_{o}^V(\bm{s})^{-1}  \right)^{-1} \\
        & = \left({\bm{\Sigma}_{A,t}^V}^{-1} + 0 \bm{\Sigma}_{o}^V(\bm{s})^{-1}  \right)^{-1} \\
        & = \bm{\Sigma}_{A,t}^V \\
        & = \bm{\Sigma}_{t-1}^V + \bm{\Sigma}_{A,n}
    \end{aligned}
    \end{equation}
\end{itemize}
Combining the points above, and assuming that our last on-road glance is $T \geq 0$ time-steps back, we estimate that
\begin{equation}
    \bm{\Sigma}_t^V \approx \bm{\Sigma}_{o}^V + T \,\bm{\Sigma}_{A,n} \approx T \,\bm{\Sigma}_{A,n}   \,.
\end{equation}
The predicted belief is in principle another convolution over the state transition function, and consequently, we can get that
\begin{equation}
    \bm{\Sigma}_{t+1}^V \approx (T+1) \,\bm{\Sigma}_{A,n}  \,.
\end{equation}
We can then show that
\begin{equation}
\begin{aligned}
    \vert \bm{\Sigma}_{t+1}^V \vert & \approx \vert (T+1) \,\bm{\Sigma}_{A,n} \vert \\
    & \approx (T+1) ^ d\, \vert \bm{\Sigma}_{A,n} \vert \\
    & \approx (T+1) ^ d \frac{\vert \bm{A} \vert^2}{\vert\bm{\Sigma}_s^V\vert^2 \left\vert \left(\bm{\Sigma}_s^V\right)^{-1} + {\bm{\Sigma}_n}^{-1} \right\vert^3}
\end{aligned}
\end{equation}
Here, $d$ is the dimensionality of $\bm{s}^V\in \mathbb{R}^d$. Specifically, we can now  assume that the agent will look on the road if 
\begin{equation}
    g_{\text{epist},r=1} - \underbrace{g_{\text{epist},r=0}}_{=0} + g_r > 0 \,.
\end{equation}
Consequently, the agent will also glance on-road if this condition holds for the lower bound of $g_{\text{epist},r=1} - g_{\text{epist},r=0}$ established in Equation~\eqref{eq:epistemic_advantage}, which allows us to derive the on-road glance condition\footnote{Because this uses a lower bound for $g_{\text{epist},r=1}$, the condition is conservative: in reality, even smaller values of $\vert\bm{\Sigma}_{t+1}^V\vert$ may suffice to trigger on-road glances, but this possibility is neglected here for simplicity.}
\begin{equation}\label{eq:on_road_condition}
    \vert\bm{\Sigma}_{o}^V\vert \left(\exp(- 2 g_r) - 1\right) < \vert\bm{\Sigma}_{t+1}^V\vert \approx (T+1) ^ d \frac{\vert \bm{A} \vert^2}{\vert\bm{\Sigma}_s^V\vert^2 \left\vert \left(\bm{\Sigma}_s^V\right)^{-1} + {\bm{\Sigma}_n}^{-1} \right\vert^3} \, .
\end{equation}
Therefore, we can approximate the average off-road glance duration\footnote{Given that equation~\eqref{eq:on_road_condition} was using a lower bound for the epistemic value calculation, the given values here are an overestimation.}, which is
\begin{equation}\label{eq:glance_duration}
\begin{aligned}
    \overline{T} & \approx \left( \frac{\vert \bm{\Sigma}_{o}^V \vert \, \left( \exp(-2 g_r) - 1 \right)}{\vert A \vert^2}\vert\bm{\Sigma}_{s}^V\vert^2 \left\vert{\bm{\Sigma}_{s}^V}^{-1} + \bm{\Sigma}_{n}^{-1} \right\vert^3 \right)^{1/d} - 1 \\
\end{aligned}
\end{equation}
From Equation~\eqref{eq:glance_duration}, it can be predicted that a lower value of $g_r$ (i.e., a larger cost for on-road glances) will result in longer off-road glances. Additionally, more accurate observations during on-road glances (i.e., lower values of $\vert \bm{\Sigma}_{o}^V \vert$) will result in shorter off-road glances as well. Under the assumption of looming-based perception~\cite{schumann2025active}, where closer objects can be perceived more accurately, this would mean objects further away would result in longer off-road glances. This seems reasonable, as the potential for interactions necessitating exact knowledge about the other agent is low.

\subsection{The influence on norm compliance on the frequency of belief updates}\label{app:norm_influence}
It can be seen from Equation~\eqref{eq:glance_duration} that the glance duration $\overline{T}$ depends on the variance $\bm{\Sigma}_n$ associated with the projected normative probability. In particular, using Minkowski's determinant inequality~\cite{horn2012matrix} and Jensen's inequality, we have
\begin{equation}\label{eq:norm_influence_pred}
    (\overline{T} + 1)^{\frac{d}{3}} \;\propto\; \left\lvert {\bm{\Sigma}_{s}^V}^{-1} + \bm{\Sigma}_n^{-1} \right\rvert
    \;>\; \left\lvert \bm{\Sigma}_{s}^V \right\rvert^{-1} + \left\lvert \bm{\Sigma}_n \right\rvert^{-1} \, .
\end{equation}
From this, we can infer that $\overline{T}$ increases as the uncertainty in the normative probability $\left\lvert \bm{\Sigma}_n \right\rvert$ decreases\footnote{Here, a reduction in uncertainty corresponds to a decrease in the Loewner order \cite{horn2012matrix}; that is, we assume $\overline{T}_1 > \overline{T}_2$ if $\bm{\Sigma}_{n,1} \prec \bm{\Sigma}_{n,2}$, though the converse need not hold.}. Intuitively, stricter norms create a stronger bias that helps the agent constrain the growth of uncertainty in its belief. Conversely, looser norms, or the extreme case of $\lvert \bm{\Sigma}_n \rvert^{-1} = 0$ (no norms or norm violations by surrounding agents), result in shorter off-road glances, or potentially no off-road glance at all.

\end{document}